\PassOptionsToPackage{table,xcdraw}{xcolor}
\documentclass{article}
\usepackage[utf8]{inputenc}
\usepackage{geometry}
\usepackage{graphicx}
\usepackage{bm}
\usepackage{amsmath}
\usepackage[normalem]{ulem}
\usepackage{csvsimple}
\usepackage{graphicx}
\usepackage{color,soul}
\usepackage[
  backend=biber,
  style=chem-acs,
  articletitle=true,
  maxbibnames=999,
  minbibnames=999
]{biblatex}

\usepackage[colorlinks=true, citecolor=black, urlcolor=blue]{hyperref}
\usepackage{pgfplotstable}
\usepackage{tabularx}
\usepackage{graphicx}
\usepackage{adjustbox}
\usepackage{geometry}
\usepackage{authblk}
\usepackage{tabularx}
\usepackage{float}
\usepackage{amsmath}
\usepackage{siunitx}

\usepackage[table,xcdraw]{xcolor}
\usepackage{booktabs}

\makeatletter
\newcommand{\printfnsymbol}[1]{
  \textsuperscript{\@fnsymbol{#1}}
}

\date{}
\begin{document}

\title{Development of Ab-initio Bond-Order Force Field for Molecular Dynamics Simulations of Antimonene Polymorphs Using Reinforcement Learning}

\author[1,2]{Partha Sarathi Dutta\textsuperscript{\textdagger}}
\author[1,2]{Aditya Koneru\textsuperscript{\textdagger}}
\author[1,2]{Adil Muhammed}
\author[1,2]{Sukriti Manna}
\author[2]{Henry Chan}
\author[1,2]{Troy Loeffler}
\author[3]{Kiran Sasikumar}
\author[1,2]{Subramanian KRS Sankaranarayanan\textsuperscript{*}}

\affil[1]{Department of Mechanical and Industrial Engineering, University of Illinois,Chicago, Illinois 60607, United States}
\affil[2]{Center for Nanoscale Materials, Argonne National Laboratory, Lemont, Illinois 60439, United States}
\affil[3]{Avant-garde Materials Simulation Deutschland GmbH, Alte Strasse 2, Merzhausen 79249, Germany}
\affil[ ]{\textsuperscript{*} E-mail: skrssank@uic.edu}

\maketitle
\def\thefootnote{\textdagger}\footnotetext{P.S.D and A.K. contributed equally to this paper}\def\thefootnote{\arabic{footnote}}
\def\thefootnote{*}\footnotetext{Corresponding Author}\def\thefootnote{\arabic{footnote}}
\maketitle
\begin{abstract}
Antimonene, a 2D allotrope of antimony has gained popularity as a 2D material for its ideal bandgap, good stability, high carrier mobility, and strong spin-orbit coupling. Understanding the structure and dynamics of antimonene polymorphs is of broad interest for diverse applications, including sensing, optoelectronics and energy storage. But despite the potential applications, there is scarcity of interatomic potentials to describe its nanoscale interactions and simulate its behavior in molecular dynamics (MD) studies. Here, in this study, we employed a hierarchical multi-reward reinforcement learning approach based on continuous action Monte Carlo tree search (c-MCTS) to find the optimal Tersoff potential parameters for modeling antimonene. These parameters were fitted to an ab-intio derived training data set comprising of crystal lattice structure, cohesive energy, equation of state, elastic constants, and phonon dispersion curves of two polymorphs of antimonene: $\beta$-antimonene and $\alpha$-antimonene, which served as the training dataset. The performance of our potentials was evaluated by predicting the thermal conductivity and its temperature dependence, with comparisons made to reference DFT calculations to assess their accuracy. We also conducted mechanical fracture simulations along the armchair (AC) and zigzag (ZZ) directions, analyzing the temperature-dependent variations in fracture behavior. Using our c-MCTS workflow, we identify two best performing Tersoff potential candidates and perform a detailed analysis of their pairwise interactions, angular terms, and bond order terms to understand the differences in their performance and property predictions. This study establishes a foundation for reliable interatomic potentials for antimonene, facilitating the simulation of its various mechanical and thermal applications.

\end{abstract}
\begin{center}\footnotesize
This is the authors' unedited submitted manuscript, subsequently accepted for publication in \textit{The Journal of Physical Chemistry C}. Copyright \textcopyright{} 2026 American Chemical Society. For the version of record, use the ACS Articles on Request link. Journal DOI: \href{https://doi.org/10.1021/acs.jpcc.6c06479}{10.1021/acs.jpcc.6c06479}.
\end{center}

\newpage
\section*{Introduction}

The successful isolation of graphene led to a tremendous interest in 2D materials\supercite{novoselov2004electric} because of it's wide ranging applications in the field of electronics, energy storage, coatings, sensors, to name a few. However, neither graphene nor other 2D materials like transition metal dichalcogenides\supercite{wang2012hybrid}, phosphorene\supercite{huang2016interaction} have a suitable bandgap thus preventing their application in some advanced electronics and optoelectronics\supercite{tan2015two}. However, antimonene, another 2D material has a high carrier mobility, suitable bandgap characteristics\supercite{song2018nonlinear} and high spin orbital coupling. It also holds the potential to be used as an electrode in carbon dioxide reduction reaction\supercite{li2017unlocking}, hole transport layer in perovskite solar cells\supercite{wang2018bandgap}, and energy storage in sodium ion batteries and supercapacitors\supercite{wang2019antimonene}. It is proved to be highly stable at normal temperature and pressure conditions\supercite{ares2018recent}. Furthermore, studies have shown that the thermal conductivity of antimonene can increase by a factor of 5.6 when the applied strain is increased from -1\% to 5.6\%\supercite{zhang2017strain}.

There are several experimental methods reported in the literature for synthesis of antimonene namely mechanical exfoliation, liquid-phase exfoliation\supercite{tao2017antimonene}, chemical vapor deposition (CVD), molecular beam epitaxy (MBE)\supercite{niu2020large}, electrochemical exfoliation\supercite{su2019halogenated}, solution-phase synthesis\supercite{peng2019solution}, and oxidation-driven atomic restructuring\supercite{souza2020oxidation}. However, each of these synthesis methods has its own limitations, such as scalability issues, potential introduction of impurities, and costly procedures. Therefore, computational modeling tools like Density Functional Theory (DFT) and Molecular Dynamics (MD) can be more suitable to study the thermal transport and mechanical fracture of antimonene because they allow to simulate material behavior at different conditions and gain atomic level insight which can be costly and challenging to achieve experimentally. DFT, although more accurate than MD, is computationally expensive for studying the mechanical and thermal properties of larger antimonene systems over extended timescales. This is because DFT solves quantum mechanical equations to determine electronic structures, whereas MD utilizes classical physics to simulate atomic interactions over longer durations. MD simulations utilize parameter-based force fields, which are mathematical models designed to replicate the potential energy surface (PES) of a material system and model important microscopic properties like crystal lattice structure, cohesive energy, equation of state (EOS), elastic constants, and phonon dispersion. 

There are several available forcefields like Lennard-Jones (LJ)\supercite{schwerdtfeger2024100}, Embedded Atom Method (EAM)\supercite{daw1984embedded}, Modified Embedded Atom Method (MEAM)\supercite{baskes1992modified}, Stillinger-Weber (SW)\supercite{stillinger1985computer}, Tersoff\supercite{tersoff1988new}, Gaussian Approximation potential (GAP)\supercite{bartok2010gaussian}, Reactive Forcefield (ReaxFF)\supercite{van2001reaxff}, etc for modeling a broad range of material systems. However, particularly for antimonene, there exists only a SW potential\supercite{jiang2017parameterization} (see supplementary section), and it has several limitations. Firstly, it predicts a significant acoustic-optical gap for the $\beta$-antimonene as compared to DFT which means a reduced interaction between the acoustic and optical branches and inaccurate modeling of the thermal transport\supercite{peng2017conflicting}. At lower temperatures, the SW potential underestimates the specific heat of $\beta$-antimonene. For the equation of state's prediction of both $\beta$-antimonene and $\alpha$-antimonene, the SW potential predicts a higher curvature and a different strain-energy response as compared to DFT both in the tensile and compressive region suggesting potential inaccuracies in modeling the material's mechanical response, also evident from the significant overprediction of the elastic constants of $\alpha$-antimonene. Thus, leveraging the well-established reliability of classical MD simulations for modeling various 2D materials at nanometer and nanosecond scales, and acknowledging the current lack of appropriate empirical potentials for antimonene, our goal is to create a bond-order-based potential that can accurately capture its mechanical and thermal properties.

In this study, we have used the Tersoff potential for modeling antimonene as it can effectively account the directional nature of the bonding and the angular dependencies of bond\supercite{tersoff1988new}. It can also accurately capture the bond order effect which is essential to accurately capture the local covalent interactions\supercite{fan2019minimal}. 
Determining the optimized Tersoff potential parameters for such a complex multi-objective optimization depends greatly on the choice of the optimizer. Optimization algorithms like Genetic Algorithms (GA)\supercite{manna2023database} and Particle Swarm Optimization (PSO)\supercite{natarajan2020particle} suffer from premature convergence and scalability issue as the dimension of the search space increase. Bayesian Optimization (BO)\supercite{wu2016hierarchical}, is a probabilistic model and can be computationally expensive with high-dimensional searches. Additionally, in multi-objective problems where multiple properties are being fitted simultaneously, there is a risk of introducing biases due to the selection of weights assigned to each objective. To mitigate this issue, we employed a hierarchical rewards-based Monte Carlo Tree Search algorithm, which balances exploration and exploitation of the search space without the need for predefined weights\supercite{koneru2022multi, koneru2023multi, koneru2024ab, koneru2024machine,  manna2022learning}.

The Monte Carlo Tree Search optimization algorithm obtained a balance between the exploitation and exploration using a strategy called the Upper Confidence Bound (UCB) formula. This balance allows the MCTS algorithm to navigate high-dimensional search spaces efficiently and adapt itself based on the quality of parameter search results\supercite{browne2012survey}. It's also scalable with increasing problem complexity of multi-dimensional optimization tasks such as fitting to the lattice constants, energetics, equation of state, elastics, phonon at the same time and efficiently learn the dependencies between these properties\supercite{browne2012survey}. The global search by MCTS was followed by a local search by the simplex algorithm\supercite{nabli2009overview}. 

After obtaining the Tersoff potential parameters from the optimization framework, we tested the performance of our potentials in predicting the thermal conductivity and mechanical fracture of antimonene, as well as their variation with temperature. We reported two sets of Tersoff potential parameters and analyzed their pairwise, angular, and bond order terms to understand the reasons for their differing predictions. A more comprehensive explanation of the Tersoff functional form, the optimization framework used, and the procedures for calculating the mechanical and thermal properties are provided in the subsequent section.

\section*{Methods}

\subsection*{Ab initio training data generation}

Our training set includes the properties of two polymorphs of antimonene: $\beta$-antimonene and $\alpha$-antimonene, both of which exhibit non-planar structures. Previous findings\supercite{carrasco2023antimonene} as well as our DFT calculations confirm that $\beta$-antimonene is the most stable form. The inclusion of both the polymorphs enhance the transferability of the potential allowing for the prediction of various antimonene configurations under different conditions.

We employed DFT to determine the crystal lattice constants, cohesive energy, equation of states, elastic constants of both $\beta$-antimonene and $\alpha$-antimonene and phonon dispersion curve of $\beta$-antimonene. Only $\beta$-antimonene have stable phonons. These values served as target inputs for our RL-based framework to model the Tersoff potential parameters. The DFT calculations were conducted using the Vienna Ab initio Simulation (VASP) Package \supercite{blochl1994improved} to compute the electronic structures. The Projector Augmented Waves (PAW)\supercite{blochl1994improved} technique and Perdew-Burke-Ernzerhof (PBE) functional\supercite{perdew1996generalized} was used as the exchange-correlation functional in our DFT calculations. To ensure a balance between computational efficiency and accuracy, we set the plane wave energy cutoff to 500 eV. The energy convergence criteria for our simulations were set at 10$^{-6}$ eV for electronic iterations and 10$^{-5}$ eV for ionic relaxation, ensuring high accuracy in our computational results. $\Gamma$-centered $k$-point grid was used with a density of 0.035 \(\text{\AA}^{-1}\). 

To derive the elastic tensor, we applied finite lattice distortions \supercite{de2015charting,mckinney2018ionic,wu2018characterization} to the simulation cell of magnitude 0.015 \(\text{\AA}\) so that the system is in the harmonic regime. This method involved incrementally deforming the lattice and computing the resulting stresses, which allowed us to extract the elastic constants (Cij) through stress-strain analysis. For phonon calculations, displaced configurations were generated using Phonopy\supercite{togo2015first} and interatomic force constants were calculated using VASP's Density Functional Perturbation Theory (DFPT)\supercite{baroni2001phonons}.

\subsection*{Molecular dynamics simulation setup}

The role of the reinforcement learning (RL) agent is to obtain tersoff potential parameters whose predicted properties are close to the target DFT calculations. These predictions of properties were done by the Large-scale Atomic/Molecular Massively Parallel Simulator (LAMMPS)\supercite{thompson2022lammps} tool. Ensuring that the initial configurations are in their minimum energy state is crucial before performing these calculations. This was achieved using the conjugate gradient method\supercite{nazareth2009conjugate}, with the force and energy convergence criteria around 10$^{-12}$ eVÅ$^{-1}$ and 10$^{-12}$ eV, respectively. During our simulations, a barostat was employed to maintain a pressure of 1 bar. Additionally, we used a 3 × 3 × 1 supercell configuration to balance computational efficiency with accuracy.

Following optimization, we computed the material properties used for fitting. These properties as discussed earlier include the lattice constants, cohesive energies, equations of state, elastic constants, and phonon dispersion curves. The lattice parameters, which reflect the material’s structural arrangement, are directly obtained from the optimized unit cell dimensions. Cohesive energy is calculated per atom by dividing the total potential energy of the optimized structure by the number of atoms. To determine the equations of state, we applied incremental strains to the material and calculated the cohesive energies corresponding to these strains. For the elastic constants, we subjected the material to deformations in different directions and calculated the elastic constants as the ratio of the developed stress to the applied strain in each direction.

Phonon dispersion curves were determined using the phonopy tool\supercite{togo2023first}, which utilizes the finite difference method. For computing the dynamical matrix necessary for phonon calculations, we employed a 6 × 6 × 1 supercell and a 4 × 4 × 1 k-point grid, ensuring that interatomic forces were below 0.02 eV/Å before adjusting atomic displacements. The interatomic forces required for molecular dynamics (MD) simulations were computed using LAMMPS with the optimized Tersoff potential parameters.

\subsection*{Multi-objective reinforcement learning framework}

\begin{figure}[hbt!]
	\centering 
	\includegraphics[width=1\textwidth]{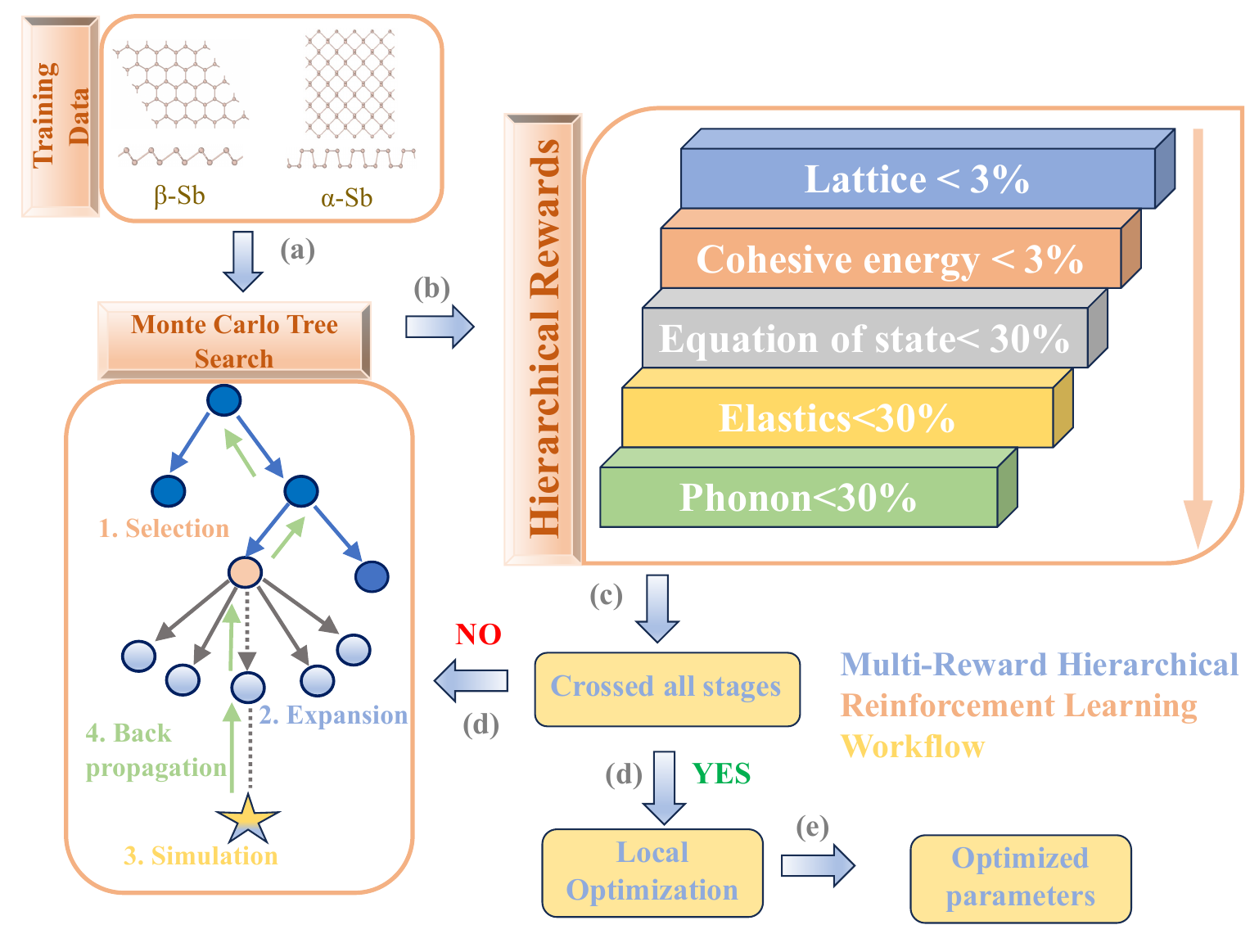}
	\caption{Workflow utilized to obtain Tersoff potential parameters for antimonene. The process involved obtaining training data from DFT calculations, followed by global optimization using a hierarchical, multi-reward-based Monte Carlo tree search. This global optimization was followed by a local search using the simplex algorithm.}
	\label{fig:methods}
\end{figure}

We have used reinforcement learning based continuous Monte Carlo Tree Search algorithm for finding the optimal Tersoff potential parameters as illustrated in figure \ref{fig:methods}. We have used five properties to model both the polymorphs of antimonene: crystal lattice structure, cohesive energy, equation of state, elastic constants, and phonon dispersion. So in this kind of multi-objective and multi-dimensional searches, one effective way of performing the optimization is to assign weights for all the properties. However, specifying weights in the optimization framework may introduce biases. In order to avoid it, we introduced hierarchy in the search algorithm. So first we fitted to the crystal lattice constants followed by the cohesive energy, equation of state, elastic constants, and phonon dispersion and this order was based on the importance of the properties. As it is very fundamental to capture the crystal lattice structure or the arrangement of atoms in the structure which necessitated the placement of the crystal lattice structure to be in the top of the order. The cohesive energy was placed second because it denotes how strongly the atoms are binded with each other. It was followed by the equation of state, elastic constants, and phonon dispersion. We have used the phonon dispersion of $\beta$-antimonene because only $\beta$-antimonene had stable phonons. For the optimizer to transition from fitting one property to another, we employed error tolerances. The error tolerance of lattice constants and cohesive energy was 3\%, and the error tolerance for the equation of state, elastic constants, phonons were 30\% each. This meant that only when the MCTS finds a tersoff potential parameter where the \% error in capturing the crystal lattice constants of both the polymorphs was less than 3 \% it moves to the next stage of fitting to the cohesive energy of both the polymorphs and if it passes the error tolerance of cohesive energy it progresses to the next stages of fitting to the equation of state, followed by elastic constants, and phonon dispersion. 

The continuous MCTS algorithm had four stages:  selection, expansion, simulation, and backpropagation and each node of the algorithm denoted a fourteen dimensional Tersoff potential parameter. The algorithm's reward was decided by the closeness of the target property with the predicted properties by the optimized potential parameter. In the selection stage, a child node is selected from the parent node based on the Upper Confidence Bound formula. The UCB score helps in balancing the exploitation and exploration of the parameter search, i.e., it helps in balancing between nodes which has shown great results and the unsearched nodes. This ensures that the algorithm does not get stuck in a local minima and continues to explore nodes with potentially better fitting. In the expansion stage, the nodes with the lowest score is selected and expanded by creating additional child nodes and forming new parameters to be evaluated. By focusing on nodes with the lowest score, the algorithm ensures that it search around nodes that can yield better results. In the simulation or playout stage, the algorithm performs molecular dynamics simulation to evaluate different properties predicted by the parameter sets to understand its performance and how close are the predicted properties as compared to the target properties. In the backpropagation stage, the scores obtained in the simulations are propagated backwards updating the scores of the child nodes and the parent nodes in the tree and adjusting the UCB scores in the process. All these steps ensures that the knowledge gained from each step influences the future decision of the algorithm leading to a more effective search.

Effective sampling of the parameter space is done through adaptive sampling and uniqueness factor. In adaptive sampling, the parameters are sampled in a way that the distance between the sampled parameter and the current parameter are based on the score. Lower is the score of the current parameter, closer is the sampled parameter as compared to the current parameter. In the window scaling scheme, the sampled parameters are not varied more than 15\% of the ranges of current parameter to ensure that the parameter does not drifts too much and the optimizer does not move far from the minima. The adaptive sampling and the window scaling scheme ensures that the RL-optimizer searches around the minima to explore potentially better solution but in this kind of a strategy the chances of obtaining degenerate or similar sets are too high. Therefore, we introduced a uniqueness factor so that the optimizer identifies degenerate sets. In this study we started with 50 parent nodes and each parent node had 4 child nodes. Each child node executed 5 playouts. The depth of the tree was chosen as 7 and the exploration constant as 80. The exploration constant in the UCB formula helps decide to balance between exploration and exploitation in the selection stage of the MCTS algorithm. 

The learning strategy implemented consists of two primary components: exploitation and exploration. During the exploitation phase, the focus is on attaining the minimum score, whereas, in the exploration phase, the aim is to investigate or visit previously unvisited nodes. The UCB method serves as the strategy to balance between exploitation and exploration, with the UCB formula determining which node to select during tree traversal. It calculates a score for each node that combines the node's reward and an exploration term, which is influenced by the number of visits to the node and its parent. The UCB score is given by:
\begin{equation}
     UCB(\theta_j) = \sum_{H_{stage}} -min(r_1,r_2,.....,r_{n_i})+c.f(\theta_j).\sqrt{\frac{lnN_i}{n_i}}
 \label{}
\end{equation}

Here, the variable $\theta_j$ represents the j-th node within the tree structure. The term $H_{stage}$ denotes the  hierarchical stage within this structure. The notation $r_{n_i}$ refers to the reward associated with a node, where $i$ indicates the number of playouts. The constant $c$ is an exploration constant crucial for balancing the exploration-exploitation trade-off. The function $f(\theta_j)$ quantifies the uniqueness of node j, differentiating nodes based on specific characteristics or features. Finally, $N_i$ and $n_i$ represent the number of visits to the parent and child nodes, respectively. We have reported two RL-optimized tersoff potential parameters: ML-Tersoff and ML-Tersoff-1.

\subsection*{Lattice thermal conductivity computation}

We investigated the thermal conductivity of antimonene sheets through equilibrium molecular dynamics (EMD) simulations based on the Green-Kubo formalism, which relates macroscopic properties like thermal conductivity to microscopic fluctuations of a system at equilibrium. Each system was first equilibrated at the desired temperature using an NPT ensemble, after which the micro-canonical ensemble (NVE) was employed to sample the heat current autocorrelation needed for the thermal conductivity calculation, over a temperature range of 200 K to 600 K. A timestep of 0.5 fs was used throughout, with the initial equilibration carried out for 0.5 ns. Heat flux vectors were computed in LAMMPS, with the formulation accounting for kinetic energy, potential energy, and the relevant stress components, expressed as:

\begin{equation}
     J = \sum E_iv_i + \sum S_iv_i
 \label{}
\end{equation}

where $v_i$ represents the velocity of atom $i$, $E_i$ denotes the per-atom energy (including both potential and kinetic energy), and $S_i$ signifies the per-atom stress tensor. Using the Green-Kubo formula, we calculated the component of thermal conductivity ($k_{\alpha\beta}$) as follows:

\begin{equation}
     k_{\alpha\beta} = \frac{1}{VK_BT^2}\int_0^{\tau}<J_{\alpha}(0)J_{\beta}(t)>dt
 \label{}
\end{equation}

Here  $<J_{\alpha}(0)J_{\beta}(t)>$ denotes the heat current autocorrelation function (HCACF), V is the volume, $\tau$ represents the autocorrelation length, T is the temperature maintained, and $K_B$ denotes the Boltzmann constant. The volume of the $\beta$-antimonene sheet was obtained by multiplying its surface area by a nominal thickness of 1.8 nm \supercite{zhang2017strain}. This value matches the thickness used in previously reported DFT calculations, allowing our EMD results to be directly compared with the DFT based literature. Simulations were run on a box containing a single antimonene sheet with 5400 atoms with dimensions of 18.5 nm and 21 nm along the ZZ and AC directions, and a 500 ps autocorrelation period, with heat flux vectors sampled every 10 timesteps, was found to give a well-converged HCACF at this system size and a reasonable decay profile. Each simulation encompassed 100 autocorrelation periods, with thermal conductivity calculated using data from the final five autocorrelation lengths to minimize potential errors. At each temperature, the simulations were repeated with ten different initial seeds, and their mean and error are reported in the following sections.

\subsection*{Mechanical fracture calculation}

Following the calculation of thermal conductivity, we performed mechanical fracture analysis on antimonene sheets across a temperature range of 200 K to 600 K, since temperature can significantly affect fracture toughness and crack propagation, by applying incremental strain along the armchair (AC) and zigzag (ZZ) directions. A simulation box containing a single layer of $\beta$-antimonene, consisting of 4480 atoms with dimensions of 16 nm and 20 nm along the ZZ and AC directions, respectively, was constructed and equilibrated at each temperature using the same random seed to ensure consistency across simulations. An NPT ensemble was used for all mechanical fracture simulation. During equilibration, pressure was allowed to relax along both the x and y directions, whereas during straining, only the direction perpendicular to the applied strain was allowed to relax, and the strained direction was deformed at the fixed strain rate of 0.0001 $\mathrm{ps}^{-1}$. The equilibrated sheet was subjected to incremental strain until fracture occurred, and all simulations were executed using the LAMMPS molecular dynamics package. To assess the anisotropy of the material, the same procedure was applied along both the AC and ZZ directions. This analysis enabled us to understand how antimonene-based devices would perform under various thermal conditions, identify failure mechanisms, and establish a safe operating range.

\subsection*{Phonon mode analysis}

To have an in-depth understanding of the thermal conductivity, we performed a modal analysis of the two potentials and investigated the impact of the ZA mode on thermal conductivity and calculated the potential wells of both the optimized sets: ML-Tersoff and ML-Tersoff-1. The ZA mode is characterized by vibrations perpendicular to the plane of the material. Therefore, we displaced the stable low-buckled antimonene unit cell in the z-direction considering two scenarios: with box relaxation and without box relaxation. The two atoms in the unit cell were displaced in the opposite direction and thus the structure transformed from low-buckled to flat and then again low-buckled. The DFT calculations were executed using VASP, and the MD simulations were conducted using LAMMPS. For the case with box relaxation, we incrementally displaced the atoms in the z-direction, relaxed the simulation box in the x and y directions while keeping the box dimension in the z direction fixed, as antimonene is a 2D material, and then measured the potential energy. For the case without box relaxation, we displaced the atoms in the z-direction without allowing the box to relax and measured the potential energy.

\subsection*{Gr\"uneisen parameter estimation}

Mode-resolved Gr\"uneisen parameters were computed to quantify the anharmonic response of phonon modes to changes in the system volume. The volume dependence of phonon frequencies was evaluated using a finite-difference approach using phonopy. Specifically, uniformly scaled lattice configurations corresponding to $\pm 0.5\%$ volumetric strain were generated, and the resulting phonon frequencies were calculated for each configuration. The derivative of the phonon frequency with respect to volume was then approximated using central finite differences based on these strained structures. Interatomic forces required for the phonon calculations were obtained using LAMMPS with the optimized Tersoff potentials, while VASP calculations were used as the density functional theory reference. For the two-dimensional antimonene system, the effective volume was defined using the simulation cell volume with a fixed out-of-plane vacuum spacing, ensuring consistency across all strained configurations.

\section*{Results and Discussions}

\subsection*{Tersoff parameters obtained via reinforcement learning optimization}

The Tersoff potential parameters optimized using the RL framework referred henceforth as ML-Tersoff and ML-Tersoff-1 are listed in Table \ref{tab:Table1}, each offering unique strengths in modeling the properties of antimonene.

\begin{table}[!ht]
    \centering
    
    \caption{RL-optimized Tersoff potential parameters of antimonene}
    \label{tab:Table1}

    \setlength{\arrayrulewidth}{0.1mm}
    \setlength{\tabcolsep}{10pt}
    \renewcommand{\arraystretch}{1.5}
    
    \begin{tabular}{c c c}
    \hline \hline
        ~ & ML-Tersoff & ML-Tersoff-1 \\ \hline \hline
        $m$ & 1.00000 & 1.00000 \\ \hline
        $\gamma$ & 1.53800 & 1.72860 \\ \hline
        $\lambda_3$ (\AA$^{-1}$) & 3.38350 & 4.03870 \\ \hline
        $c$ & 121310 & 473120 \\ \hline
        $d$ & 219.679 & 475.786 \\ \hline
        $\theta$ & -0.0323000 & -0.0641000 \\ \hline
        $n$ & 2.03780 & 1.78560 \\ \hline
        $\beta$ & 0.631700 & 0.887600 \\ \hline
        $\lambda_2$ (\AA$^{-1}$) & 0.708100 & 0.481400 \\ \hline
        $B$ (eV) & 25.9352 & 19.6201 \\ \hline
        $R$ (\AA) & 3.76370 & 3.23090 \\ \hline
        $D$ (\AA) & 1.32490 & 1.18710 \\ \hline
        $\lambda_1$ (\AA$^{-1}$) & 3.28150 & 3.41310 \\ \hline
        $A$ (eV) & 6077.11 & 12848.4 \\ \hline
    \hline \hline
    \end{tabular}
\end{table}

\begin{table}[!ht]
    \centering
    
    \caption{Lattice parameters, cohesive energies, and elastic constants: DFT vs ML-Tersoff and DFT vs ML-Tersoff-1}
    \label{tab:Table2} 

    \setlength{\arrayrulewidth}{0.1mm}
    \setlength{\tabcolsep}{10pt}
    \renewcommand{\arraystretch}{1.5}
    \begin{center}
    \begin{tabular} {c c c c c c c }
    \hline \hline
    ~ & \multicolumn{3}{c}{$\beta$-antimonene} & \multicolumn{3}{c}{$\alpha$-antimonene} \\
    \hline \hline
        ~ & DFT & ML-Tersoff & ML-Tersoff-1 & DFT & ML-Tersoff & ML-Tersoff-1\\ \hline \hline
         a (Å) & 4.12 & 4.08 & 4.18 & 4.32 & 4.13 & 4.22 \\ \hline
        b (Å) & 4.12 & 4.08 & 4.18 & 5.01 & 5.13 & 4.90\\ \hline
        $\gamma$ (deg) & 120 & 120 & 120 & 90.00 & 90.00 & 90.00\\ \hline
        E$_{coh}$ (eV/atom) & -2.62 & -2.63 & -2.62 & -2.60 & -2.54 & -2.61\\ \hline
        $C_{11}$ (Gpa) & 14.00 & 13.98 & 9.73 & 16.00 & 15.85 & 14.87\\ \hline
        $C_{12}$ (Gpa) & 3.00 & 1.40 & 2.13 & 9.00 & 5.28 & 7.43\\ \hline
        $C_{22}$ (Gpa) & 14.00 & 13.98 & 9.73 & 12.00 & 12.66 & 11.57\\ \hline
        $C_{66}$ (Gpa) & 5.00 & 6.29 & 3.80 & 12.00 & 7.41 & 8.21\\ \hline
    
    \end{tabular}
    \end{center}
\end{table}

\subsection*{Evaluation of the potentials on the training set: modeling lattice structure, cohesive energy, equation of state, elastic constants, and phonon properties}

\begin{figure}[htbp]
    \centering
    \setlength{\abovecaptionskip}{-10pt} 
    \includegraphics[width=1\textwidth]{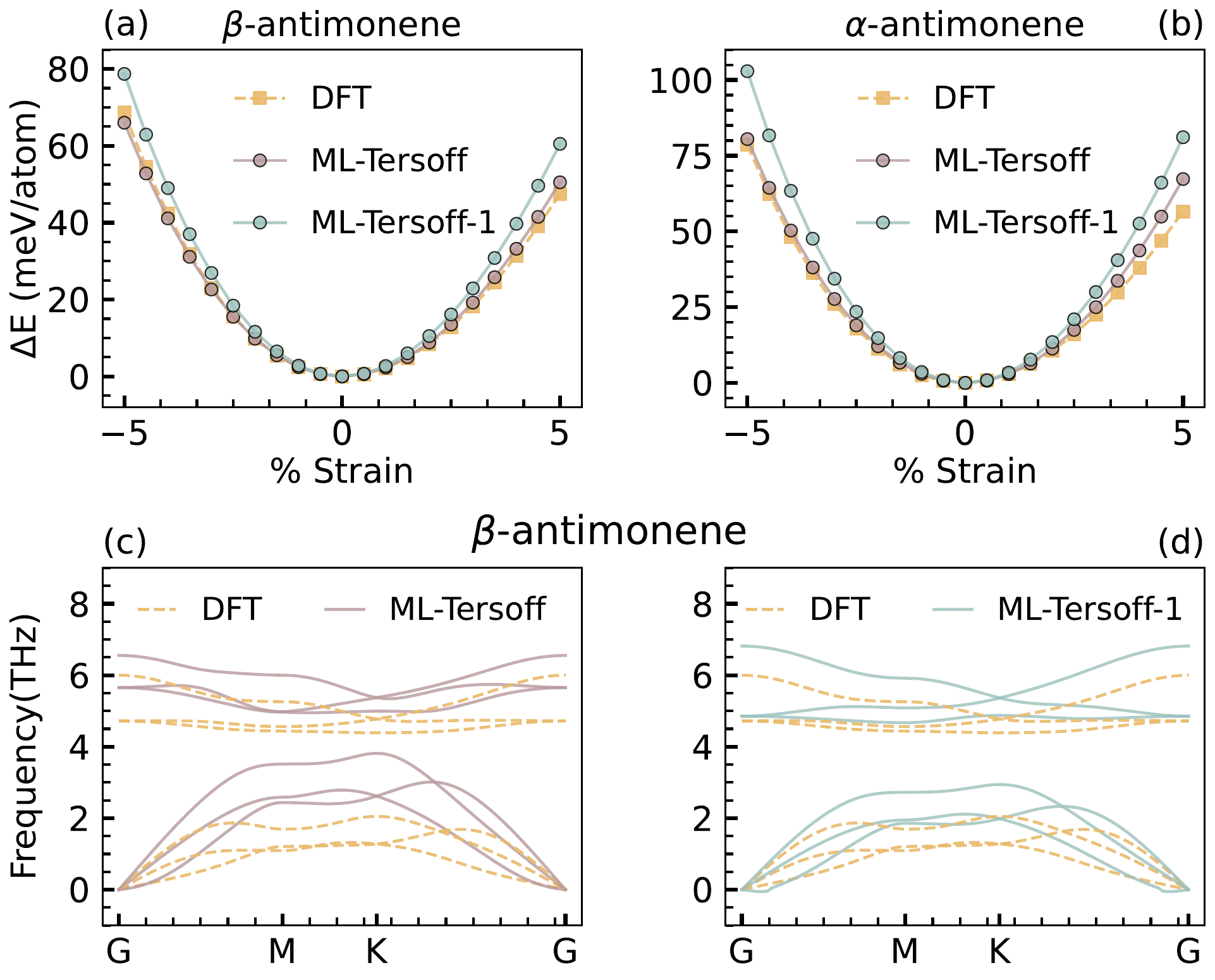}
    \caption{Equation of states and phonon dispersion curves computed by ML-Tersoff and ML-Tersoff-1 for the antimonene polymorphs, compared with reference DFT data.}
    \label{fig:eos&phonon}
\end{figure}

We then analyzed the properties predicted by both potentials derived from our RL workflow.
The detailed performance of both potentials in modeling the properties are mentioned in Table \ref{tab:Table2} and Fig. \ref{fig:eos&phonon}. The ML-Tersoff potential models the crystal lattice constants \(a\) and \(b\) of $\beta$-antimonene with a 0.9\% error relative to the DFT values, whereas the ML-Tersoff-1 shows a 1.6\% error. For $\alpha$-antimonene, the ML-Tersoff potential exhibits a 4.4\% error in modeling the crystal lattice constant \(a\) and a 2.4\% error in modeling the crystal lattice constant \(b\). Conversely, the ML-Tersoff-1 potential has a 2.2\% error in modeling the crystal lattice constant \(a\) and a 2\% error in modeling the crystal lattice constant \(b\) for $\alpha$-antimonene.

Both potentials model the cohesive energy of $\beta$-antimonene exceptionally well, achieving values almost equal to the DFT results. ML-Tersoff-1 also predicts the cohesive energy of $\alpha$-antimonene close to the DFT value, while ML-Tersoff shows a 2.3\% error. Regarding the performance in modeling the equation of state, both potentials fit the equation of state closely to DFT, as seen in Figure \ref{fig:eos&phonon}. The ML-Tersoff potential's predicted equation of state is particularly close to DFT, thus predicting the longitudinal elastic constants $C_{11}$ and $C_{22}$ exceptionally well for both polymorphs. As shown in Table \ref{tab:Table2}, the ML-Tersoff potential predicts $C_{11}$ and $C_{22}$ for $\beta$-antimonene as 13.98, compared to the target DFT value of 14. For $\alpha$-antimonene, it predicts $C_{11}$ as 15.85 with a target DFT value of 16, and $C_{22}$ as 12.66 with a target DFT value of 12. However, ML-Tersoff underpredicts the elastic constant $C_{12}$ for both the polymorphs. $C_{12}$ denotes the coupling between the longitudinal strain in one direction and the transverse strain in the other direction. Additionally, ML-Tersoff shows slight disagreement in predicting the elastic constant $C_{66}$, which represents the material response to shear stress applied in the xy direction. On the other hand, ML-Tersoff-1 underpredicts the longitudinal elastic constants $C_{11}$ and $C_{22}$ compared to ML-Tersoff, but its prediction of the elastic constant $C_{12}$ is slightly more accurate.

As shown in Figure \ref{fig:eos&phonon}, an analysis of the phonon spectra reveals that the ML-Tersoff potential exhibits scaled-up phonon frequencies, particularly in the acoustic branches, compared to the reference DFT values. In contrast, the acoustic branches predicted by the ML-Tersoff-1 potential are relatively closer to the DFT values. Since the acoustic branches primarily govern the thermal transport properties of a material, greater weight was assigned to fitting the acoustic branches during the optimization process. The scaled-up acoustic branches in the ML-Tersoff potential suggest that the modeled interatomic forces are stronger, resulting in phonons with higher group velocities and, consequently, higher thermal conductivities across various temperatures, as observed in the equilibrium molecular dynamics (EMD) calculations. These deviations could also affect the prediction of other mechanical and thermal properties of antimonene. Also, while analyzing the different components of the Tersoff potential functional form, we observed that for ML-Tersoff, the attractive dome of the pairwise plot is wider, and the angular and bond order terms are higher compared to ML-Tersoff-1. This may correlate with its higher elastic constants and scaled-up phonons.

Finally, we compared the properties predicted by the potentials ML-Tersoff and ML-Tersoff-1 with the existing Stillinger-Weber potential (see Supporting Information S2.3, S2.4, and S2.5). The Stillinger-Weber potential accurately models the crystal lattice structure, cohesive energy, and elastic constants of $\beta$-antimonene. However, the predicted curvature of the equation of state curve in both the tensile and compressive regions differs significantly from the reference DFT calculations. Additionally, the predicted phonon dispersion curve and specific heat deviate from DFT results, particularly in the acoustic-optical gap, which is predicted to be more than twice the value given by DFT. A higher acoustic-optical gap suggests reduced acoustic-optical scattering, leading to incorrect modeling of thermal conductivity\supercite{peng2017conflicting}.

For $\alpha$-antimonene, the Stillinger-Weber potential predicts the crystal lattice structure and cohesive energy with less than 3\% error. However, similar to $\beta$-antimonene, the predicted equation of state for $\alpha$-antimonene shows significant deviations from DFT results. Since the elastic constants are directly related to the second derivative of the energy with respect to the strain components, these deviations lead to a substantial overestimation of the elastic constants of $\alpha$-antimonene: $C_{11}$ by 261\%, $C_{22}$ by 699\%, $C_{12}$ by 591\%, and $C_{66}$ by 449\%.

\subsection*{Examination of the functional components of the Tersoff potential}

\begin{figure}[htbp]
    \centering
    \setlength{\abovecaptionskip}{-10pt} 
    \includegraphics[width=1\textwidth]{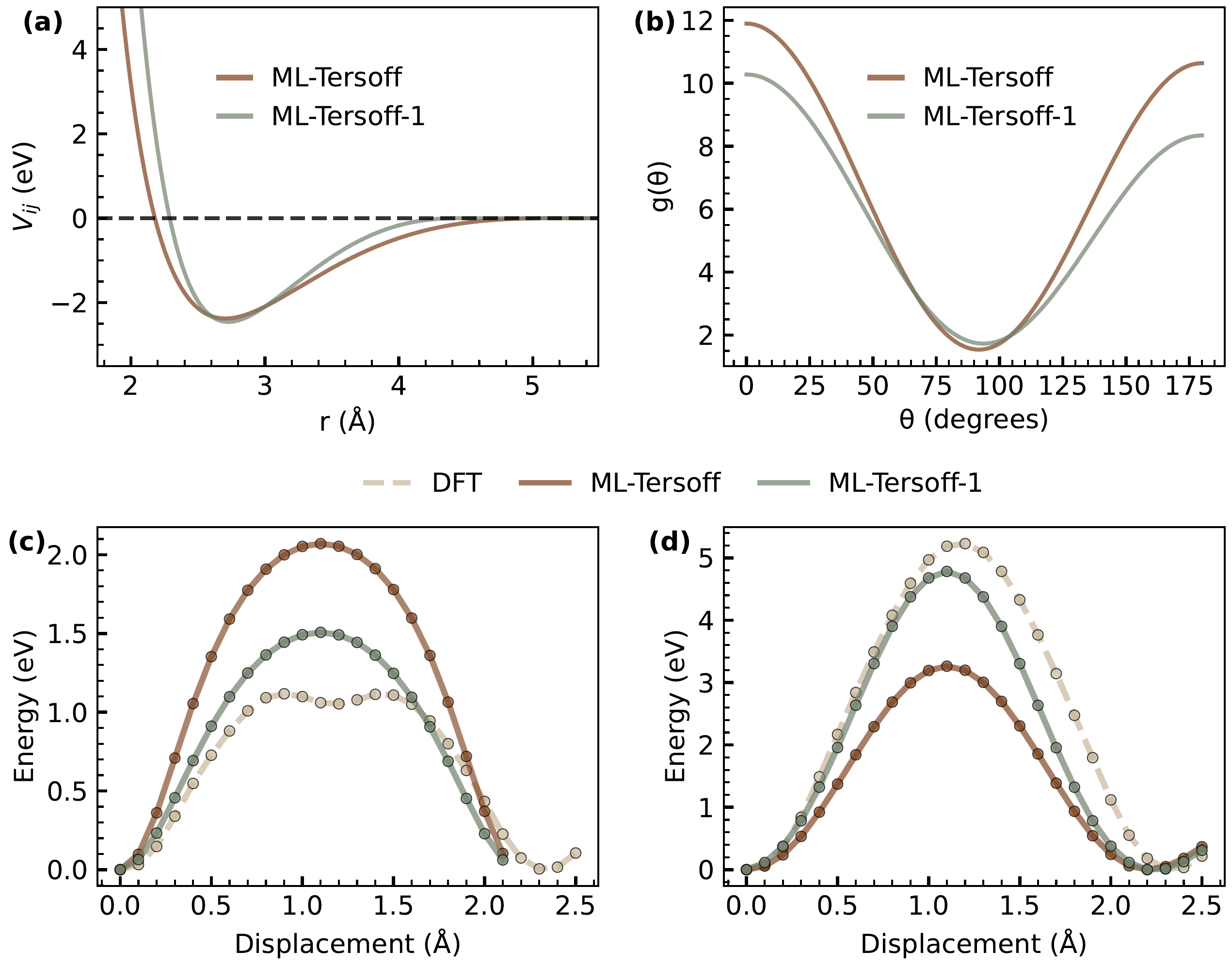}
    \caption{Comparison of (a) pairwise interactions and (b) angular terms for ML-Tersoff and ML-Tersoff-1. Potential energy variation of ML-Tersoff, ML-Tersoff-1, and DFT as a function of displacement along the normal modes (out-of-plane direction): (c) with box relaxation and (d) without box relaxation. All energies are normalized with respect to the relaxed, undisplaced reference structure.}
    \label{fig:Pairwise_angular_potwell}
\end{figure}

In this section, we analyzed the different components of the Tersoff functional form-namely, the pairwise, angular, and bond-order terms and examined their relation to the predicted properties. Figure \ref{fig:Pairwise_angular_potwell}a shows the pairwise term and Figure \ref{fig:Pairwise_angular_potwell}b the angular term of the Tersoff functional form. Figure S6a and S6b in the supporting information shows the bond order term depicting the variation of the bond order with radial distance \( r \) and angle \(\theta\) in a polar plot, and Figure S6c and S6d presenting the surface plot. In the pairwise plot in Figure \ref{fig:Pairwise_angular_potwell}a, the attractive dome of the ML-Tersoff is wider compared to ML-Tersoff-1. The attractive dome is the region where the material exhibits attractive forces, stabilizing the material by holding the atoms together\supercite{tersoff1988new}. A wider attractive dome suggests that the material experiences higher attractive forces over a wider range, implying more robust interatomic attractions and higher elastic constants. This is because stronger bonds allow the material to better resist external forces, resulting in higher elastic constants and stiffer interatomic interactions. Consequently, the material tends to fracture at lower critical strains, as predicted by ML-Tersoff in both the armchair and zigzag directions.  The phonon dispersion is also influenced by the force constants: materials with higher force constants exhibit higher phonon frequencies and scaled-up acoustic branches\supercite{wei1992ab} as predicted by ML-Tersoff.

It can be seen that the angular term of ML-Tersoff is higher compared to ML-Tersoff-1. The angular term in the Tersoff potential denotes the dependence of the potential energy on the bond angle between the atoms. When this term is higher, the potential energy increases more rapidly with deviations from the equilibrium bond angle. This means the material has higher resistance to changes and deformation forces, leading to higher elastic constants\supercite{tersoff1988new} modeled by ML-Tersoff. This higher resistance to bond angle deviations contributes to the material's overall stiffness and ability to withstand external forces.

Examining the bond-order in figure S6, it can be observed that the term \( b_{ij} \) at the equilibrium radial distance and equilibrium angle for ML-Tersoff is higher at 0.86 compared to ML-Tersoff-1, which is 0.79. The calculations were done under the assumption that, for any three atoms \(i\), \(j\), and \(k\) (with \(j\) positioned as the central atom), atoms \(i\) and \(k\) exhibit identical characteristics. A higher bond order term indicates that the bond strength is significantly influenced by the local atomic environment and a more accurate description of the mechanical properties\supercite{pastewka2012bond}. As illustrated in Equation 1 in the supporting information, the bond-order term influences the pair-wise term, and it's effects were already incorporated in plotting the pairwise terms.  

\subsection*{Examining the potential energy landscape of antimonene}

We conducted a modal analysis of antimonene to understand the impact of the ZA mode, or out-of-plane vibrations (z-direction), on the predicted properties. The ZA mode significantly influences the phononic properties of 2D materials, affecting their thermal conductivity and mechanical stability. In our analysis, we displaced the atoms in the z-direction, causing the structure to transition from low-buckled to flat configuration. We measured the potential energy, which represents the response of the ZA mode to this structural change. We analyzed two scenarios: relaxed and unrelaxed configurations and aimed to understand the effect of in-plane relaxation on the ZA mode.

Figure \ref{fig:Pairwise_angular_potwell}c and Figure \ref{fig:Pairwise_angular_potwell}d shows the potential well of antimonene formed by displacing the atoms in the z-direction and measuring the potential energy: (a) with box relaxation and (b) without box relaxation. As the atoms were displaced in the z-direction, the low-buckled antimonene gradually transitioned to a flat configuration. Upon further displacement in the z-direction, the structure returned to the low-buckled configuration. Being the most stable structure, the energy of the low-buckled configuration was the lowest. However, as the structure transformed from low-buckled to flat, the energy increased, reaching its maximum when the structure was flat. Further displacement caused the flat configuration to transition back to a low-buckled state, accompanied by a decrease in potential energy, indicating a shift from the less stable flat configuration to the more stable low-buckled configuration. For the DFT case with relaxation, a slight dip in energy when the configuration is flat suggests some metastability that the Tersoff potentials could not capture.  In fact, both bismuthene and antimonene are known to form flat configurations on common metal surfaces\supercite{hogan2021theoretical}.

In the case with box relaxation, the material could adjust its coordinates freely in response to the out-of-plane displacement, allowing it to relieve internal stress and find a more energetically favorable position. In contrast, without box relaxation, the material could not relax the internal stress caused by the out-of-plane displacement. Consequently, the potential energy of the system with box relaxation was lower than that of the system without box relaxation. 

Comparing both scenarios, we find that the higher peak in the potential energy curve for the ML-Tersoff potential in the relaxed case indicates strong interatomic bonding and a stiff lattice structure, leading to higher elastic constants and suggesting that phonons travel through the lattice more efficiently, enhancing thermal transport. Meanwhile, the DFT calculations provide a more nuanced picture; in the relaxed state, they account for comprehensive electronic interactions and quantum mechanical effects, thereby capturing the slight dip in the potential energy curve when the structure becomes flat\supercite{kresse1996efficient}. The highest energy for DFT in the unrelaxed state suggests significant internal stresses when in-plane relaxation is not permitted.

\subsection*{Performance assessment on the test set: Thermal conductivity predictions}

The properties discussed previously were evaluated at 0 K, primarily focusing on the performance of our potentials on the training dataset. However, to further assess the capabilities of these potentials in predicting the dynamic behavior of antimonene, we investigated their predictions of thermal conductivity and mechanical fracture. This analysis was particularly focused on $\beta$-antimonene, as it is the most stable polymorph.

\begin{figure}[htbp]
    \centering
    \includegraphics[width=1\textwidth]{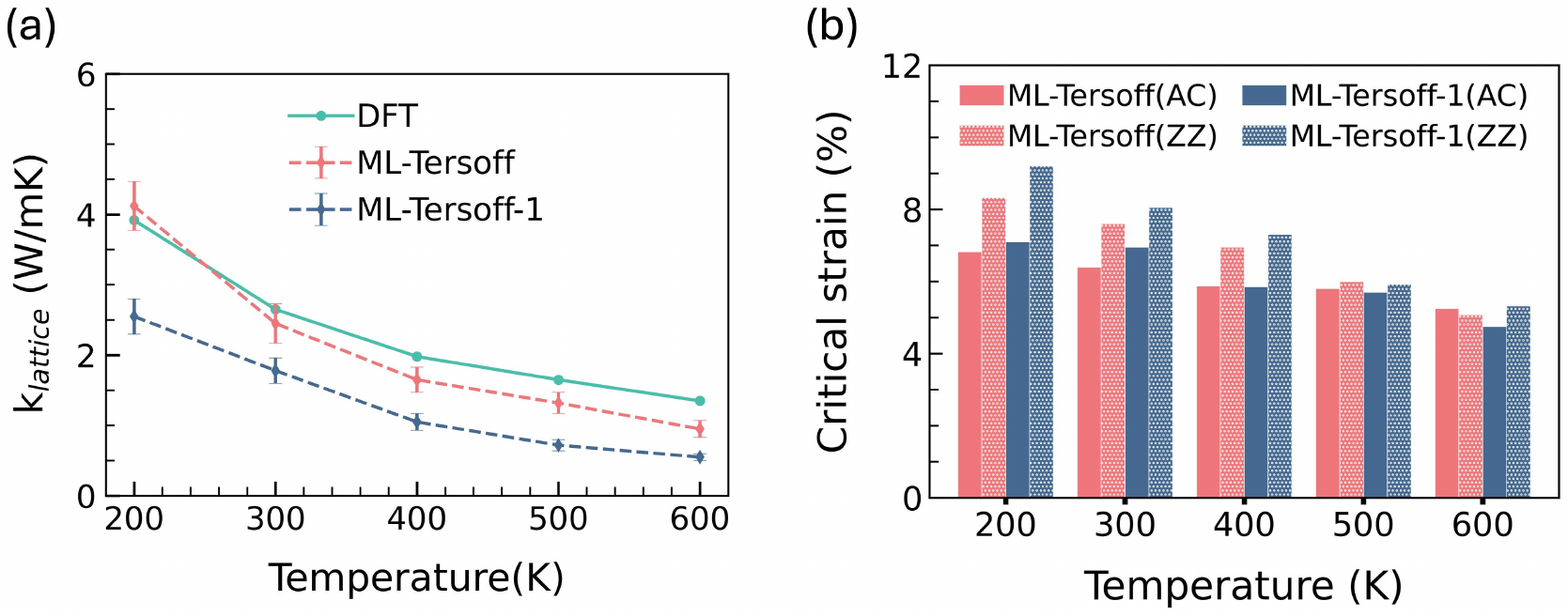}
	\caption{ (a) Predictions of the variation in thermal conductivity of $\beta$-antimonene with temperature by ML-Tersoff and ML-Tersoff-1, compared against DFT\supercite{zhang2017strain} data (b) Variation of the fracture strain with temperature as predicted by the ML-Tersoff and ML-Tersoff-1 models for $\beta$-antimonene in the armchair and zigzag directions.}
	\label{fig:themomechanical}
\end{figure}

\begin{figure}[htbp]
    \centering
    \includegraphics[width=1\textwidth]{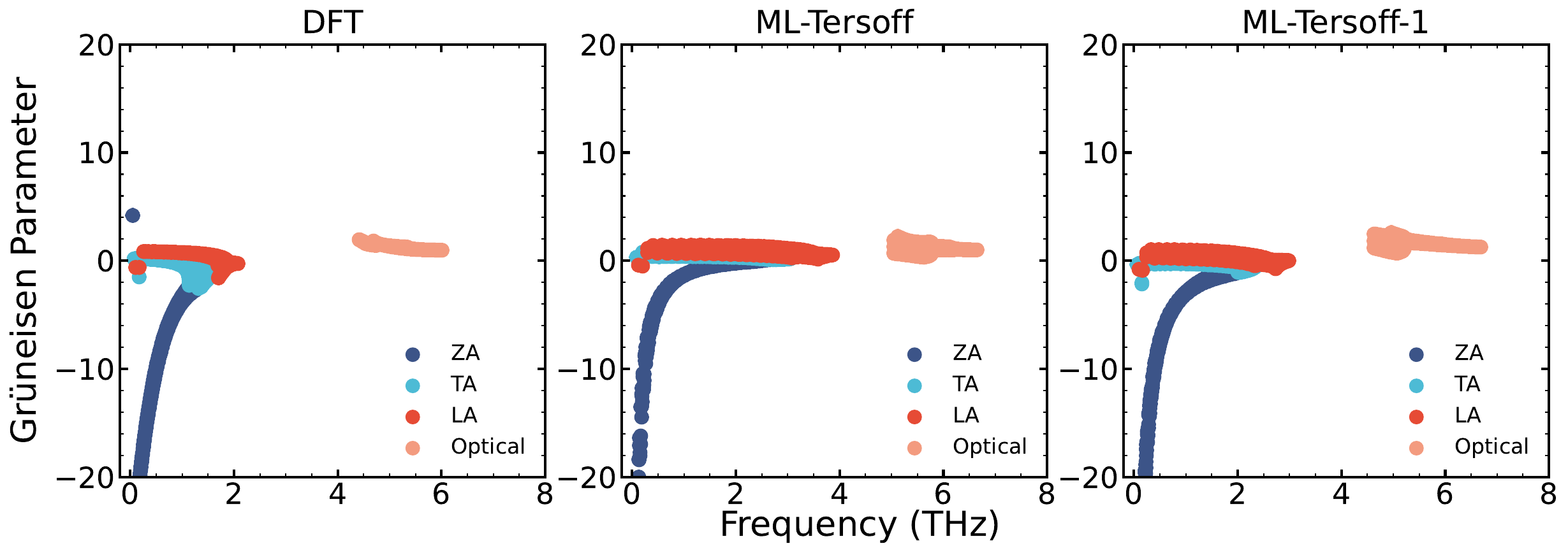}
	\caption{ Mode gruneisen parameters predicted by ML-Tersoff, ML-Tersoff-1 and compared against reference DFT calculations.}
	\label{fig:gruneisen}
\end{figure}

Figure \ref{fig:themomechanical}(a) shows the variation of thermal conductivity with temperature using the EMD method. EMD method uses equilibrium simulations and the Green-Kubo relations to derive thermal conductivity from heat flux fluctuations, which is effective for studying the bulk properties of antimonene and understanding its intrinsic thermal behavior\supercite{matsubara2017equivalence}.

The decrease in thermal conductivity with temperature as predicted from EMD method, can be attributed to increased phonon-phonon scattering. At higher temperatures, the amplitude of atomic vibrations increases, leading to more frequent interactions between phonons. These interactions scatter phonons, which are the primary carriers of heat in non-metallic solids, thereby reducing the mean free path of phonons and consequently lowering thermal conductivity. This phenomenon is reported across various materials, including 2-D materials like stanene\supercite{cherukara2016ab}, quasi one-dimensional materials, cuprates, and silicon carbide, where similar temperature-dependent behaviors have been observed\supercite{so2013influences, smith2005origin, fang2012electronic}.

Notably, the ML-Tersoff potential demonstrates excellent agreement with the DFT benchmarks, validating its accuracy in describing anharmonic effects. In contrast, ML-Tersoff-1 underestimates the thermal conductivity. This discrepancy is primarily attributed to the phonon spectrum differences, specifically the acoustic branches. The scaling of the acoustic branches suggests that the interatomic interactions predicted by ML-Tersoff are stiffer than those predicted by ML-Tersoff-1. Acoustic branches directly influence thermal conductivity because, unlike optical branches, they represent long-wavelength lattice vibrations that have higher group velocities and are thus more effective in transporting heat\supercite{ziman2001electrons}. Another factor affecting thermal conductivity is the acoustic-optical gap\supercite{peng2017conflicting}. A larger acoustic-optical gap results in reduced acoustic-optical scattering, leading to higher thermal conductivity. In the phonon dispersion curve, it can be seen that the acoustic-optical gap of ML-Tersoff-1 is indeed larger than that of ML-Tersoff. However, the effect of the scaled-up acoustic branches is more significant than that of the acoustic-optical gap. Consequently, ML-Tersoff consistently exhibits higher thermal conductivity compared to ML-Tersoff-1.
 
\subsection*{Performance assessment on the test set: Mechanical fracture predictions}

We subsequently evaluated the temperature-dependent mechanical fracture behavior for both potentials along the armchair (AC) and zigzag (ZZ) directions, as shown in Figure \ref{fig:themomechanical}(b). The antimonene sheet was subjected to uniaxial tensile loading, and the critical strain at fracture was recorded. The critical strain in the armchair and zigzag directions was different for both potentials, indicating anisotropy and suggesting that mechanical fracture simulations are dependent on the crystallographic direction. Notably, the critical strain in the ZZ direction is higher than in the AC direction at lower temperatures, and the difference between the critical strains in the AC and ZZ directions diminishes at higher temperatures. This implies that the antimonene sheet is more resistant to fracture at lower temperatures in the ZZ direction and that temperature also influences the material's anisotropy\supercite{akash2021nanomechanics}. As temperature increases, thermal agitation likely affects the bond strengths and atomic interactions within the material, reducing the disparity in mechanical strength between the two directions. Table S2 in the supplementary section provides a detailed comparison of the critical strains and stresses in both directions with reference DFT values reported in the literature.

As discussed in the earlier section, the elastic constants of ML-Tersoff are higher than those of ML-Tersoff-1, indicating that it predicts a stiffer material with greater resistance to applied stress. Such increased stiffness is generally associated with reduced structural flexibility, which can limit the ability of the material to accommodate deformation prior to failure. As a result, the ML-Tersoff model tends to exhibit fracture at lower critical strains compared to ML-Tersoff-1, particularly at lower temperatures where thermal effects are minimal. This behavior is consistent with a more brittle response, where the material undergoes failure with limited deformation beyond the elastic regime\supercite{xue2012ductile}.

\subsection*{Prediction of gruneisen parameters}

As shown in Figure \ref{fig:gruneisen}, both ML-Tersoff and ML-Tersoff-1 reproduce the overall mode-dependent Grüneisen trends of the DFT reference, including weak positive optical-mode anharmonicity and strongly negative ZA behavior at low frequency. Although some quantitative differences are present, particularly in the low-frequency ZA region, the Grüneisen distributions of the two models remain broadly similar. This suggests that the observed difference in thermal conductivity does not arise solely from the mode-resolved Grüneisen parameters, but rather from their combined interplay with differences in phonon dispersion and the resulting transport characteristics.

\subsection*{Conclusion}

In this study, we fitted Tersoff potential parameters to model the properties of both $\beta$-antimonene and $\alpha$-antimonene using hierarchical multi-reward reinforcement learning based on Monte Carlo Tree Search. The MCTS employed the UCB formula to balance exploration and exploitation, along with adaptive sampling and a window scaling scheme for a more efficient search. We developed two optimized Tersoff potential parameter sets, named ML-Tersoff and ML-Tersoff-1. Both sets were fitted to match the crystal lattice structure, cohesive energy, equation of state, and elastic constants of both polymorphs, as well as the phonon dispersion curve of $\beta$-antimonene. Both ML-Tersoff and ML-Tersoff-1 accurately captured these properties, with ML-Tersoff, in particular, predicting the longitudinal elastic constants with an accuracy comparable to DFT, though its predicted phonon dispersion curve was scaled up.
To test the transferability of our potentials, we predicted the thermal conductivity and its variation with temperature. Both potentials predicted a decrease in thermal conductivity with increasing temperature due to enhanced Umklapp scattering, as well as a reduction in the critical strain of fracture with rising temperature. The thermal conductivity predicted by ML-Tersoff was higher than that predicted by ML-Tersoff-1, while the critical strain of fracture for ML-Tersoff was lower than that for ML-Tersoff-1. This difference is mainly attributed to ML-Tersoff's scaled-up phonon dispersion and higher elastic constants. We analyzed the different components of the Tersoff functional form—the pairwise term, angular term, and bond order term to understand the underlying causes of their predictions. We also analyzed the ZA mode and its relation to the prediction of structural and thermal properties.

\section*{Acknowledgements}
This research was funded by the U.S. Department of Energy through the Office of Science, specifically under the Office of Basic Energy Sciences program focused on Data, Artificial Intelligence, and Machine Learning at DOE Scientific User Facilities (Award No. 34532, Digital Twins initiative). Portions of this work were conducted at the Center for Nanoscale Materials and the Center for Nanophase Materials Sciences, user facilities operated by Argonne National Laboratory and Oak Ridge National Laboratory under the DOE Office of Science. Computational resources were provided by the National Energy Research Scientific Computing Center (NERSC), a DOE Office of Science user facility supported under Contract No. DE-AC02-05CH11231.

\section*{Supporting Information}

Supplementary material accompanying this article is available at no cost.

\begin{itemize}
  \item Supplementary Information: Extended descriptions of computational methods, additional results, computation of properties, and further analyses that complement the main text.
\end{itemize}

\section*{Data Availability}
Training data computed in this work can be provided upon reasonable request. 

\section*{Data and Code Availability}

The BLAST framework developed at the Center of Nanoscale Materials at Argonne National Lab was used for fitting this model for antimonene. The code, training data, and framework can be shared upon reasonable request.
(https://www.anl.gov/cnm/about-the-cnm). 

\section*{Author Contributions}
P.S.D. and A.K. contributed equally to this work. The project was conceived by A.K., P.S.D., and S.K.R.S. A.K. and P.S.D. trained and validated the bismuthene models using an ML approach developed by T.L. S.K.R.S. and H.C. provided feedback on the ML workflow and the training/validation process. Calculations were performed by A.K., P.S.D., and A.M. The performance of the bismuthene models was evaluated and analyzed by P.S.D., A.K., and A.M., with input from S.K.R.S. Training data was created by S.M and K.S.B. The manuscript was written by P.S.D., A.K., A.M., and S.K.R.S., with contributions from all co-authors. All authors discussed the results and offered comments and suggestions on various sections of the manuscript. S.K.R.S. supervised and directed the entire project.

\section*{Competing Interests}
The Authors declare no Competing Financial or Non-Financial Interests.

\printbibliography

@article{ares2018recent,
  title={Recent progress on antimonene: a new bidimensional material},
  author={Ares, Pablo and Palacios, Juan Jos{\'e} and Abell{\'a}n, Gonzalo and G{\'o}mez-Herrero, Julio and Zamora, F{\'e}lix},
  journal={Advanced Materials},
  volume={30},
  number={2},
  pages={1703771},
  year={2018},
  publisher={Wiley Online Library}
}

@article{novoselov2004electric,
  title={Electric field effect in atomically thin carbon films},
  author={Novoselov, Kostya S and Geim, Andre K and Morozov, Sergei V and Jiang, De-eng and Zhang, Yanshui and Dubonos, Sergey V and Grigorieva, Irina V and Firsov, Alexandr A},
  journal={science},
  volume={306},
  number={5696},
  pages={666--669},
  year={2004},
  publisher={American Association for the Advancement of Science}
}

@article{wang2012hybrid,
  title={Hybrid nanomaterials of SnS/carbon nanostructures for supercapacitor applications},
  author={Wang, H and Kalantar-Zadeh, K},
  journal={Nanotechnology},
  volume={7},
  pages={699--712},
  year={2012}
}

@article{tan2015two,
  title={Two-dimensional transition metal dichalcogenide nanosheet-based composites},
  author={Tan, Chaoliang and Zhang, Hua},
  journal={Chemical Society Reviews},
  volume={44},
  number={9},
  pages={2713--2731},
  year={2015},
  publisher={Royal Society of Chemistry}
}

@article{huang2016interaction,
  title={Interaction of black phosphorus with oxygen and water},
  author={Huang, Yuan and Qiao, Jingsi and He, Kai and Bliznakov, Stoyan and Sutter, Eli and Chen, Xianjue and Luo, Da and Meng, Fanke and Su, Dong and Decker, Jeremy and others},
  journal={Chemistry of Materials},
  volume={28},
  number={22},
  pages={8330--8339},
  year={2016},
  publisher={ACS Publications}
}

@article{koneru2024ab,
  title={Ab Initio-Based Bond Order Potential for Arsenene Polymorphs Developed via Hierarchical Reinforcement Learning},
  author={Koneru, Aditya and Muhammed, Adil and Balasubramanian, Karthik and Sasikumar, Kiran and Manna, Sukriti and Chan, Henry and Sankaranarayanan, Subramanian KRS},
  journal={The Journal of Physical Chemistry A},
  year={2024},
  publisher={ACS Publications}
}

@article{koneru2024machine,
  title={Machine Learning a Simple Interpretable Short-Range Potential for Silica},
  author={Koneru, Aditya and Chan, Henry and Manna, Sukriti and Banik, Suvo and Molinero, Valeria and Sankaranarayanan, Subramanian KRS},
  journal={Journal of Chemical Theory and Computation},
  year={2024},
  publisher={ACS Publications}
}

@article{song2018nonlinear,
  title={Nonlinear few-layer antimonene-based all-optical signal processing: ultrafast optical switching and high-speed wavelength conversion},
  author={Song, Yufeng and Chen, Yunxiang and Jiang, Xiantao and Liang, Weiyuan and Wang, Ke and Liang, Zhiming and Ge, Yanqi and Zhang, Feng and Wu, Leiming and Zheng, Jilin and others},
  journal={Advanced Optical Materials},
  volume={6},
  number={13},
  pages={1701287},
  year={2018},
  publisher={Wiley Online Library}
}

@article{wang2018bandgap,
  title={Bandgap-tunable preparation of smooth and large two-dimensional antimonene},
  author={Wang, Xin and He, Junjie and Zhou, Benqing and Zhang, Youming and Wu, Jiatao and Hu, Rui and Liu, Liwei and Song, Jun and Qu, Junle},
  journal={Angewandte Chemie},
  volume={130},
  number={28},
  pages={8804--8809},
  year={2018},
  publisher={Wiley Online Library}
}

@article{li2017unlocking,
  title={Unlocking the electrocatalytic activity of antimony for CO2 reduction by two-dimensional engineering of the bulk material},
  author={Li, Fengwang and Xue, Mianqi and Li, Jiezhen and Ma, Xinlei and Chen, Lu and Zhang, Xueji and MacFarlane, Douglas R and Zhang, Jie},
  journal={Angewandte Chemie},
  volume={129},
  number={46},
  pages={14910--14914},
  year={2017},
  publisher={Wiley Online Library}
}

@article{wang2019antimonene,
  title={Antimonene: From experimental preparation to practical application},
  author={Wang, Xin and Song, Jun and Qu, Junle},
  journal={Angewandte Chemie International Edition},
  volume={58},
  number={6},
  pages={1574--1584},
  year={2019},
  publisher={Wiley Online Library}
}

@article{tao2017antimonene,
  title={Antimonene quantum dots: synthesis and application as near-infrared photothermal agents for effective cancer therapy},
  author={Tao, Wei and Ji, Xiaoyuan and Xu, Xiaoding and Islam, Mohammad Ariful and Li, Zhongjun and Chen, Si and Saw, Phei Er and Zhang, Han and Bharwani, Zameer and Guo, Zilei and others},
  journal={Angewandte Chemie International Edition},
  volume={56},
  number={39},
  pages={11896--11900},
  year={2017},
  publisher={Wiley Online Library}
}

@article{niu2020large,
  title={Large-scale synthesis of strain-tunable semiconducting antimonene on copper oxide},
  author={Niu, Tianchao and Meng, Qingling and Zhou, Dechun and Si, Nan and Zhai, Shuwei and Hao, Xiamin and Zhou, Miao and Fuchs, Harald},
  journal={Advanced Materials},
  volume={32},
  number={4},
  pages={1906873},
  year={2020},
  publisher={Wiley Online Library}
}

@article{su2019halogenated,
  title={Halogenated antimonene: one-step synthesis, structural simulation, tunable electronic and photoresponse property},
  author={Su, Liumei and Tang, Xian and Fan, Xing and Ma, Dingtao and Liang, Weiyuan and Li, Yu and Zhang, Han},
  journal={Advanced Functional Materials},
  volume={29},
  number={45},
  pages={1905857},
  year={2019},
  publisher={Wiley Online Library}
}

@article{peng2019solution,
  title={Solution-phase synthesis of few-layer hexagonal antimonene nanosheets via anisotropic growth},
  author={Peng, Lucheng and Ye, Shuai and Song, Jun and Qu, Junle},
  journal={Angewandte Chemie International Edition},
  volume={58},
  number={29},
  pages={9891--9896},
  year={2019},
  publisher={Wiley Online Library}
}

@article{souza2020oxidation,
  title={Oxidation-driven formation of precisely ordered antimonene nanoribbons},
  author={Souza, Alan CR and Matos, Matheus JS and Mazzoni, Mario SC},
  journal={Journal of Physics: Condensed Matter},
  volume={32},
  number={16},
  pages={165302},
  year={2020},
  publisher={IOP Publishing}
}

@article{schwerdtfeger2024100,
  title={100 Years of the Lennard-Jones Potential},
  author={Schwerdtfeger, Peter and Wales, David J},
  journal={Journal of Chemical Theory and Computation},
  volume={20},
  number={9},
  pages={3379--3405},
  year={2024},
  publisher={ACS Publications}
}

@article{daw1984embedded,
  title={Embedded-atom method: Derivation and application to impurities, surfaces, and other defects in metals},
  author={Daw, Murray S and Baskes, Michael I},
  journal={Physical Review B},
  volume={29},
  number={12},
  pages={6443},
  year={1984},
  publisher={APS}
}

@article{baskes1992modified,
  title={Modified embedded-atom potentials for cubic materials and impurities},
  author={Baskes, Michael I},
  journal={Physical review B},
  volume={46},
  number={5},
  pages={2727},
  year={1992},
  publisher={APS}
}

@article{stillinger1985computer,
  title={Computer simulation of local order in condensed phases of silicon},
  author={Stillinger, Frank H and Weber, Thomas A},
  journal={Physical review B},
  volume={31},
  number={8},
  pages={5262},
  year={1985},
  publisher={APS}
}

@article{tersoff1988new,
  title={New empirical approach for the structure and energy of covalent systems},
  author={Tersoff, Jerry},
  journal={Physical review B},
  volume={37},
  number={12},
  pages={6991},
  year={1988},
  publisher={APS}
}

@article{bartok2010gaussian,
  title={Gaussian approximation potentials: The accuracy of quantum mechanics, without the electrons},
  author={Bart{\'o}k, Albert P and Payne, Mike C and Kondor, Risi and Cs{\'a}nyi, G{\'a}bor},
  journal={Physical review letters},
  volume={104},
  number={13},
  pages={136403},
  year={2010},
  publisher={APS}
}

@article{van2001reaxff,
  title={ReaxFF: a reactive force field for hydrocarbons},
  author={Van Duin, Adri CT and Dasgupta, Siddharth and Lorant, Francois and Goddard, William A},
  journal={The Journal of Physical Chemistry A},
  volume={105},
  number={41},
  pages={9396--9409},
  year={2001},
  publisher={ACS Publications}
}

@article{fan2019minimal,
  title={A minimal Tersoff potential for diamond silicon with improved descriptions of elastic and phonon transport properties},
  author={Fan, Zheyong and Wang, Yanzhou and Gu, Xiaokun and Qian, Ping and Su, Yanjing and Ala-Nissila, Tapio},
  journal={Journal of Physics: Condensed Matter},
  volume={32},
  number={13},
  pages={135901},
  year={2019},
  publisher={IOP Publishing}
}

@article{jiang2017parameterization,
  title={Parameterization of Stillinger-Weber potential for two-dimensional atomic crystals},
  author={Jiang, Jin-Wu and Zhou, Yu-Ping},
  journal={arXiv preprint arXiv:1704.03147},
  year={2017}
}

@article{peng2017conflicting,
  title={The conflicting role of buckled structure in phonon transport of 2D group-IV and group-V materials},
  author={Peng, Bo and Zhang, Dequan and Zhang, Hao and Shao, Hezhu and Ni, Gang and Zhu, Yongyuan and Zhu, Heyuan},
  journal={Nanoscale},
  volume={9},
  number={22},
  pages={7397--7407},
  year={2017},
  publisher={Royal Society of Chemistry}
}

@article{browne2012survey,
  title={A survey of monte carlo tree search methods},
  author={Browne, Cameron B and Powley, Edward and Whitehouse, Daniel and Lucas, Simon M and Cowling, Peter I and Rohlfshagen, Philipp and Tavener, Stephen and Perez, Diego and Samothrakis, Spyridon and Colton, Simon},
  journal={IEEE Transactions on Computational Intelligence and AI in games},
  volume={4},
  number={1},
  pages={1--43},
  year={2012},
  publisher={IEEE}
}

@article{manna2023database,
  title={A database of low-energy atomically precise nanoclusters},
  author={Manna, Sukriti and Wang, Yunzhe and Hernandez, Alberto and Lile, Peter and Liu, Shanping and Mueller, Tim},
  journal={Scientific Data},
  volume={10},
  number={1},
  pages={308},
  year={2023},
  publisher={Nature Publishing Group UK London}
}

@article{natarajan2020particle,
  title={Particle swarm based hyper-parameter optimization for machine learned interatomic potentials},
  author={Natarajan, Suresh Kondati and Caro, Miguel A},
  journal={arXiv preprint arXiv:2101.00049},
  year={2020}
}

@article{wu2016hierarchical,
  title={A hierarchical Bayesian framework for force field selection in molecular dynamics simulations},
  author={Wu, Shuoxing and Angelikopoulos, P and Papadimitriou, C and Moser, R and Koumoutsakos, Petros},
  journal={Philosophical Transactions of the Royal Society A: Mathematical, Physical and Engineering Sciences},
  volume={374},
  number={2060},
  pages={20150032},
  year={2016},
  publisher={The Royal Society Publishing}
}

@article{koneru2022multi,
  title={Multi-reward reinforcement learning based bond-order potential to study strain-assisted phase transitions in phosphorene},
  author={Koneru, Aditya and Batra, Rohit and Manna, Sukriti and Loeffler, Troy D and Chan, Henry and Sternberg, Michael and Avarca, Anthony and Singh, Harpal and Cherukara, Mathew J and Sankaranarayanan, Subramanian KRS},
  journal={The Journal of Physical Chemistry Letters},
  volume={13},
  number={7},
  pages={1886--1893},
  year={2022},
  publisher={ACS Publications}
}

@article{koneru2023multi,
  title={Multi-reward reinforcement learning based development of inter-atomic potential models for silica},
  author={Koneru, Aditya and Chan, Henry and Manna, Sukriti and Loeffler, Troy D and Dhabal, Debdas and Bertolazzo, Andressa A and Molinero, Valeria and Sankaranarayanan, Subramanian KRS},
  journal={npj Computational Materials},
  volume={9},
  number={1},
  pages={125},
  year={2023},
  publisher={Nature Publishing Group UK London}
}

@article{manna2022learning,
  title={Learning in continuous action space for developing high dimensional potential energy models},
  author={Manna, Sukriti and Loeffler, Troy D and Batra, Rohit and Banik, Suvo and Chan, Henry and Varughese, Bilvin and Sasikumar, Kiran and Sternberg, Michael and Peterka, Tom and Cherukara, Mathew J and others},
  journal={Nature communications},
  volume={13},
  number={1},
  pages={368},
  year={2022},
  publisher={Nature Publishing Group UK London}
}

@article{carrasco2023antimonene,
  title={Antimonene: a tuneable post-graphene material for advanced applications in optoelectronics, catalysis, energy and biomedicine},
  author={Carrasco, Jose A and Congost-Escoin, Pau and Assebban, Mhamed and Abell{\'a}n, Gonzalo},
  journal={Chemical Society Reviews},
  volume={52},
  number={4},
  pages={1288--1330},
  year={2023},
  publisher={Royal Society of Chemistry}
}

@article{blochl1994improved,
  title={Improved tetrahedron method for Brillouin-zone integrations},
  author={Bl{\"o}chl, Peter E and Jepsen, Ove and Andersen, Ole Krogh},
  journal={Physical Review B},
  volume={49},
  number={23},
  pages={16223},
  year={1994},
  publisher={APS}
}

@article{perdew1996generalized,
  title={Generalized gradient approximation made simple},
  author={Perdew, John P and Burke, Kieron and Ernzerhof, Matthias},
  journal={Physical review letters},
  volume={77},
  number={18},
  pages={3865},
  year={1996},
  publisher={APS}
}

@article{togo2015first,
  title={First principles phonon calculations in materials science},
  author={Togo, Atsushi and Tanaka, Isao},
  journal={Scripta Materialia},
  volume={108},
  pages={1--5},
  year={2015},
  publisher={Elsevier}
}

@article{thompson2022lammps,
  title={LAMMPS-a flexible simulation tool for particle-based materials modeling at the atomic, meso, and continuum scales},
  author={Thompson, Aidan P and Aktulga, H Metin and Berger, Richard and Bolintineanu, Dan S and Brown, W Michael and Crozier, Paul S and In't Veld, Pieter J and Kohlmeyer, Axel and Moore, Stan G and Nguyen, Trung Dac and others},
  journal={Computer Physics Communications},
  volume={271},
  pages={108171},
  year={2022},
  publisher={Elsevier}
}

@article{nazareth2009conjugate,
  title={Conjugate gradient method},
  author={Nazareth, John L},
  journal={Wiley Interdisciplinary Reviews: Computational Statistics},
  volume={1},
  number={3},
  pages={348--353},
  year={2009},
  publisher={Wiley Online Library}
}

@article{togo2023first,
  title={First-principles phonon calculations with phonopy and phono3py},
  author={Togo, Atsushi},
  journal={Journal of the Physical Society of Japan},
  volume={92},
  number={1},
  pages={012001},
  year={2023},
  publisher={The Physical Society of Japan}
}

@article{wei1992ab,
  title={Ab initio calculation of force constants and full phonon dispersions},
  author={Wei, Siqing and Chou, MY},
  journal={Physical review letters},
  volume={69},
  number={19},
  pages={2799},
  year={1992},
  publisher={APS}
}

@article{pastewka2012bond,
  title={Bond order potentials for fracture, wear, and plasticity},
  author={Pastewka, Lars and Mrovec, Matous and Moseler, Michael and Gumbsch, Peter},
  journal={MRS bulletin},
  volume={37},
  number={5},
  pages={493--503},
  year={2012},
  publisher={Cambridge University Press}
}

@article{akash2021nanomechanics,
  title={Nanomechanics of antimonene allotropes under tensile loading},
  author={Akash, Tanmay Sarkar and Subad, Rafsan ASI and Bose, Pritom and Islam, Md Mahbubul},
  journal={Physical Chemistry Chemical Physics},
  volume={23},
  number={10},
  pages={6241--6251},
  year={2021},
  publisher={Royal Society of Chemistry}
}

@article{xue2012ductile,
  title={A ductile--brittle fracture model for material ductile damage in plastic deformation based on microvoid growth},
  author={Xue, Fengmei and Li, Fuguo and Chen, Bo and Fan, Juan and Wang, Ruiting},
  journal={Computational materials science},
  volume={65},
  pages={182--192},
  year={2012},
  publisher={Elsevier}
}

@article{matsubara2017equivalence,
  title={Equivalence of the EMD-and NEMD-based decomposition of thermal conductivity into microscopic building blocks},
  author={Matsubara, Hiroki and Kikugawa, Gota and Ishikiriyama, Mamoru and Yamashita, Seiji and Ohara, Taku},
  journal={The Journal of chemical physics},
  volume={147},
  number={11},
  year={2017},
  publisher={AIP Publishing}
}

@article{cherukara2016ab,
  title={Ab initio-based bond order potential to investigate low thermal conductivity of stanene nanostructures},
  author={Cherukara, Mathew J and Narayanan, Badri and Kinaci, Alper and Sasikumar, Kiran and Gray, Stephen K and Chan, Maria KY and Sankaranarayanan, Subramanian KRS},
  journal={The journal of physical chemistry letters},
  volume={7},
  number={19},
  pages={3752--3759},
  year={2016},
  publisher={ACS Publications}
}

@article{so2013influences,
  title={Influences of temperature-dependent thermal conductivity on surface heat flow near major faults},
  author={So, Byung-Dal and Yuen, David A},
  journal={Geophysical Research Letters},
  volume={40},
  number={15},
  pages={3868--3872},
  year={2013},
  publisher={Wiley Online Library}
}

@article{smith2005origin,
  title={Origin of anomalous low-temperature downturns in the thermal conductivity of cuprates},
  author={Smith, MF and Paglione, Johnpierre and Walker, MB and Taillefer, Louis},
  journal={Physical Review B—Condensed Matter and Materials Physics},
  volume={71},
  number={1},
  pages={014506},
  year={2005},
  publisher={APS}
}

@article{fang2012electronic,
  title={Electronic scattering leads to anomalous thermal conductivity of n-type cubic silicon carbide in the high-temperature region},
  author={Fang, Xiao-Yong and Wang, Kun and Hou, Zhi-Ling and Jin, Hai-Bo and Li, Ya-Qin and Cao, Mao-Sheng},
  journal={Journal of Physics: Condensed Matter},
  volume={24},
  number={44},
  pages={445802},
  year={2012},
  publisher={IOP Publishing}
}

@book{ziman2001electrons,
  title={Electrons and phonons: the theory of transport phenomena in solids},
  author={Ziman, John M},
  year={2001},
  publisher={Oxford university press}
}

@article{hogan2021theoretical,
  title={Theoretical study of stability, epitaxial formation, and phase transformations of two-dimensional pnictogen allotropes},
  author={Hogan, Conor and Lechifflart, Pierre and Brozzesi, Simone and Voronovich-Solonevich, Sofiya and Melnikov, Alexander and Flammini, Roberto and Sanna, Simone and Holtgrewe, Kris},
  journal={Physical Review B},
  volume={104},
  number={24},
  pages={245421},
  year={2021},
  publisher={APS}
}

@article{kresse1996efficient,
  title={Efficient iterative schemes for ab initio total-energy calculations using a plane-wave basis set},
  author={Kresse, Georg and Furthm{\"u}ller, J{\"u}rgen},
  journal={Physical review B},
  volume={54},
  number={16},
  pages={11169},
  year={1996},
  publisher={APS}
}

@article{nabli2009overview,
  title={An overview on the simplex algorithm},
  author={Nabli, H{\'e}di},
  journal={Applied Mathematics and Computation},
  volume={210},
  number={2},
  pages={479--489},
  year={2009},
  publisher={Elsevier}
}

@article{zhang2017strain,
  title={Strain effects on phonon transport in antimonene investigated using a first-principles study},
  author={Zhang, Ai-Xia and Liu, Jiang-Tao and Guo, San-Dong and Li, Hui-Chao},
  journal={Physical Chemistry Chemical Physics},
  volume={19},
  number={22},
  pages={14520--14526},
  year={2017},
  publisher={Royal Society of Chemistry}
}

@article{de2015charting,
  title={Charting the complete elastic properties of inorganic crystalline compounds},
  author={De Jong, Maarten and Chen, Wei and Angsten, Thomas and Jain, Anubhav and Notestine, Randy and Gamst, Anthony and Sluiter, Marcel and Krishna Ande, Chaitanya and Van Der Zwaag, Sybrand and Plata, Jose J and others},
  journal={Scientific data},
  volume={2},
  number={1},
  pages={1--13},
  year={2015},
  publisher={Nature Publishing Group}
}

@article{mckinney2018ionic,
  title={Ionic vs. van der Waals layered materials: identification and comparison of elastic anisotropy},
  author={McKinney, Robert W and Gorai, Prashun and Manna, Sukriti and Toberer, Eric and Stevanovi{\'c}, Vladan},
  journal={Journal of Materials Chemistry A},
  volume={6},
  number={32},
  pages={15828--15838},
  year={2018},
  publisher={Royal Society of Chemistry}
}

@article{wu2018characterization,
  title={Characterization of elastic modulus across the (al 1--x sc x) n system using DFT and substrate-effect-corrected nanoindentation},
  author={Wu, Dong and Chen, Yachao and Manna, Sukriti and Talley, Kevin and Zakutayev, Andriy and Brennecka, Geoff L and Ciobanu, Cristian V and Constantine, Paul and Packard, Corinne E},
  journal={IEEE transactions on ultrasonics, ferroelectrics, and frequency control},
  volume={65},
  number={11},
  pages={2167--2175},
  year={2018},
  publisher={IEEE}
}

@article{baroni2001phonons,
  title={Phonons and related crystal properties from density-functional perturbation theory},
  author={Baroni, Stefano and De Gironcoli, Stefano and Dal Corso, Andrea and Giannozzi, Paolo},
  journal={Reviews of modern Physics},
  volume={73},
  number={2},
  pages={515},
  year={2001},
  publisher={APS}
}

@article{liu2019strain,
  title={Strain effects on the mechanical properties of Group-V monolayers with buckled honeycomb structures},
  author={Liu, Gang and Gao, Zhibin and Zhou, Jian},
  journal={Physica E: Low-dimensional Systems and Nanostructures},

  volume={112},
  pages={59--65},
  year={2019},
  publisher={Elsevier}
}

@article{wang2015atomically,
  title={Atomically thin group V elemental films: theoretical investigations of antimonene allotropes},
  author={Wang, Gaoxue and Pandey, Ravindra and Karna, Shashi P},
  journal={ACS applied materials \& interfaces},
  volume={7},
  number={21},
  pages={11490--11496},
  year={2015},
  publisher={ACS Publications}
}
\end{document}


\title{Development of Ab-initio Bond-Order Force Field for Molecular Dynamics Simulations of Antimonene Polymorphs Using Reinforcement Learning}

\author[1,2]{Partha Sarathi Dutta\textsuperscript{\textdagger}}
\author[1,2]{Aditya Koneru\textsuperscript{\textdagger}}
\author[1,2]{Adil Muhammed}
\author[1,2]{Sukriti Manna}
\author[2]{Henry Chan}
\author[1,2]{Troy Loeffler}
\author[3]{Kiran Sasikumar}
\author[1,2]{Subramanian KRS Sankaranarayanan\textsuperscript{*}}

\affil[1]{Department of Mechanical and Industrial Engineering, University of Illinois,Chicago, Illinois 60607, United States}
\affil[2]{Center for Nanoscale Materials, Argonne National Laboratory, Lemont, Illinois 60439, United States}
\affil[3]{Avant-garde Materials Simulation Deutschland GmbH, Alte Strasse 2, Merzhausen 79249, Germany}
\affil[ ]{\textsuperscript{*} E-mail: skrssank@uic.edu}

\maketitle

\newpage

\section{Methods}

\subsection*{Tersoff Interatomic Potential Functional Form for modeling}

We employ a bond-order potential with the Tersoff formalism for modeling antimonene. The total energy in the tersoff functional form is given by V, which is defined as the summation of energy contributed by each atomic pair.

\begin{equation}
     V = \frac{1}{2}\sum_i\sum_{j \neq i}f_c(r)_{ij}[f_R(r)_{ij}+b_{ij}f_A(r)_{ij}]
 \label{eq:1}
\end{equation}

\begin{equation}
    f_c(r) = 
    \begin{cases}
   1 & \text{ } r < R-D \\
   \frac{1}{2}-\frac{1}{2}sin\frac{\pi(r-R)}{2D} & \text{ } R-D < r < R+D \\
   0 & \text{ } r > R+D
    \end{cases}
    \label{}
\end{equation}

Here the energy contribution by each pair depends on their separation distance and local bonding environment. Here \(r_{ij}\) is the separation distance between the atoms, \(f_R(r)_{ij}\) is the repulsive pair potential, \(f_A(r)_{ij}\) is the attractive pair potential, \(f_c(r)_{ij}\) is the cutoff function that ensures the potential function smoothen out to zero after the cut-off distance. The $b_{ij}$ takes into account the local bonding environment and the three body interactions. \(R\) is the cut-off distance and \(D\) is the width of the smooth cut-off region and controls how smooth the transition of the cutoff function is from 1 to 0.

\begin{equation}
     f_R(r) = A.e^{-\lambda_1r}
 \label{}
\end{equation}

\begin{equation}
     f_A(r) = -B.e^{-\lambda_2r}
 \label{}
\end{equation}

\( A \), \( B \), \( \lambda_1 \), and \( \lambda_2 \) are among the various parameters that are to be optimized.

\begin{equation}
     b_{ij} = (1 +\beta^n\zeta^n_{ij})^\frac{-1}{2n}
 \label{}
\end{equation}

\( \theta_{ijk} \) denotes the angle between the bonds of atom \( i-j \) and atom \( i-k \).
 
\begin{equation}
     \zeta_{ij} = \sum_{k \neq {i,j}}f_c(r_{ik})g_{ik}(\theta_{ijk})e^{[\lambda_3(r_{ij}-r_{ik})]}
 \label{}
\end{equation}
\begin{equation}
     g(\theta) = \gamma(1 + \frac{c^2}{d^2} - \frac{c^2}{d^2+(cos\theta-cos\theta_0)^2})
 \label{}
\end{equation}

We optimized fourteen parameters of the Tersoff functional form: m, $\gamma$, $\lambda_3$(Å$^{-1}$), c, d, $\theta$, n, $\beta$, $\lambda_2$(Å$^{-1}$), B (eV), R (Å), D (Å), $\lambda_1$(Å$^{-1}$), and A (eV). 
\newpage

\section{Property comparison}

\subsection{ML-Tersoff: Phonon, DOS, and specific heat of $\beta$-antimonene}
\begin{figure}[H]
    \centering
    \includegraphics[width=1.0\textwidth]{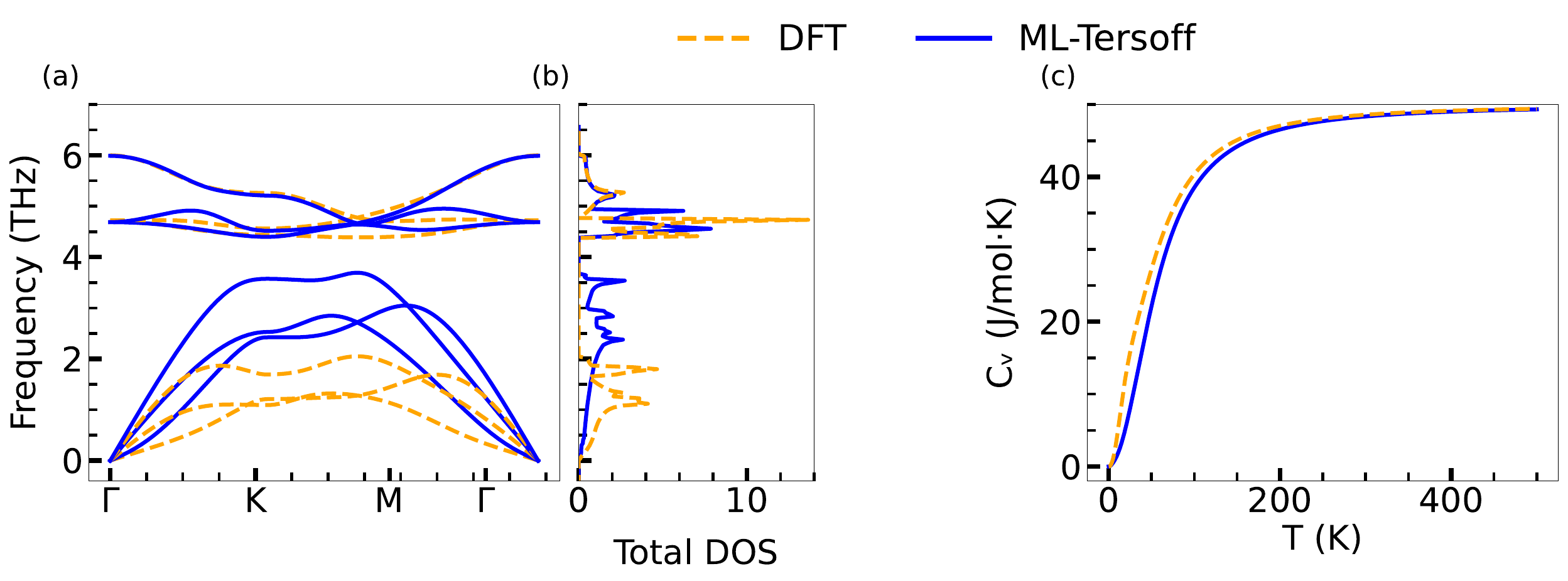}
	\caption{Prediction of (a) phonon dispersion curve, (b) density of states, and (c) the variation of specific heat with temperature by ML-Tersoff and comparison with DFT }
	\label{fig:Figure8}
\end{figure}

\subsection{ML-Tersoff-1: Phonon, DOS, and specific heat of $\beta$-antimonene}
\begin{figure}[H]
    \centering
    \includegraphics[width=1.0\textwidth]{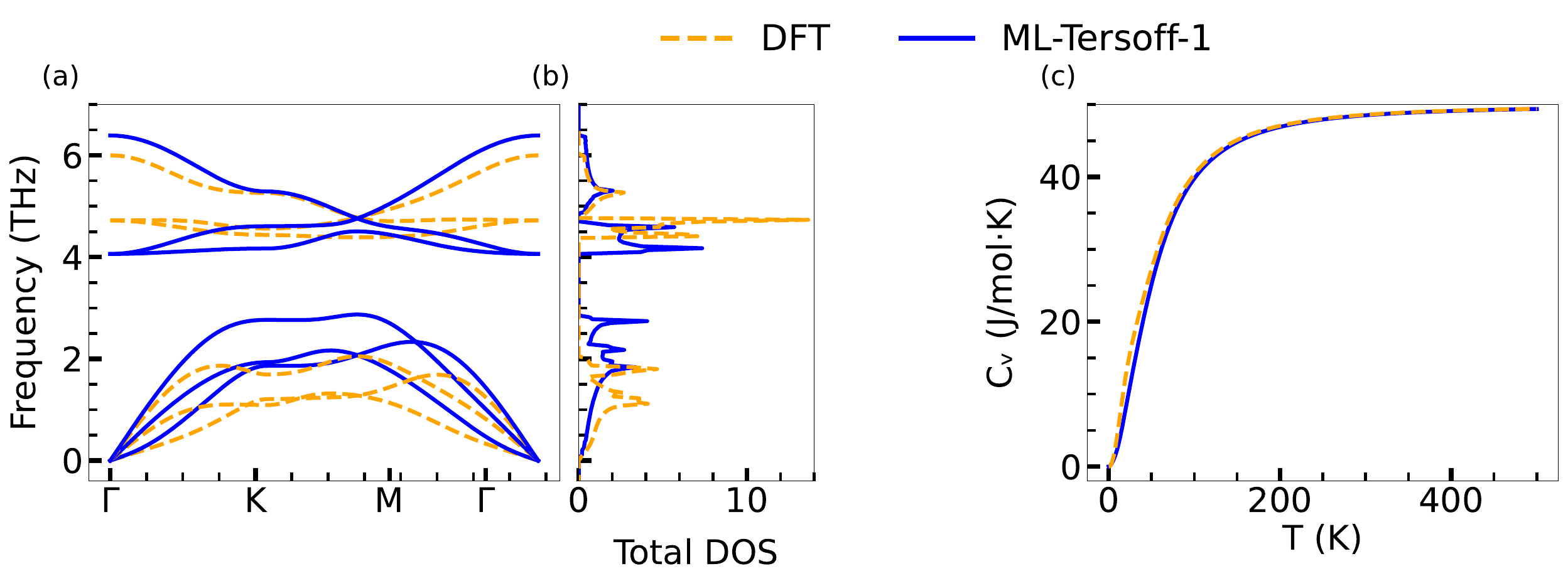}
	\caption{Prediction of (a) phonon dispersion curve, (b) density of states, and (c) the variation of specific heat with temperature by ML-Tersoff-1 and comparison with DFT }
	\label{fig:Figure8}
\end{figure}

\subsection{SW\supercite{jiang2017parameterization}: Lattice constants, cohesive energy, elastic constants of $\beta$-antimonene and $\alpha$-antimonene}

\begin{table}[!ht]
    \centering
    
    \caption{Lattice parameters, cohesive energies, and elastic constants: DFT vs SW}
    \label{tab:Table1} 

    \setlength{\arrayrulewidth}{0.1mm}
    \setlength{\tabcolsep}{10pt}
    \renewcommand{\arraystretch}{1.5}
    \begin{center}
    \begin{tabular} {c c c c c }
    \hline \hline
    ~ & \multicolumn{2}{c}{$\beta$-antimonene} & \multicolumn{2}{c}{$\alpha$-antimonene} \\
    \hline \hline
        ~ & DFT & SW & DFT & SW\\ \hline \hline
         a (Å) & 4.12 & 4.12 & 4.32 & 4.20 \\ \hline
        b (Å) & 4.12 & 4.12 & 5.01 & 4.87\\ \hline
        $\gamma$ (deg) & 120 & 120 & 90.00 & 90.00\\ \hline
        E$_{coh}$ (eV/atom) & -2.62 & -2.62 & -2.60 & -2.58\\ \hline
        $C_{11}$ (Gpa) & 14.00 & 14.05 & 16.00 & 57.68\\ \hline
        $C_{12}$ (Gpa) & 3.00 & 3.35 & 9.00 & 62.19\\ \hline
        $C_{22}$ (Gpa) & 14.00 & 14.05 & 12.00 & 95.91\\ \hline
        $C_{66}$ (Gpa) & 5.00 & 5.35 & 12.00 & 65.86\\ \hline
    
    \end{tabular}
    \end{center}
\end{table}

\subsection{SW\supercite{jiang2017parameterization}: Phonon, DOS, and specific heat of $\beta$-antimonene}
\begin{figure}[H]
    \centering
    \includegraphics[width=1.0\textwidth]{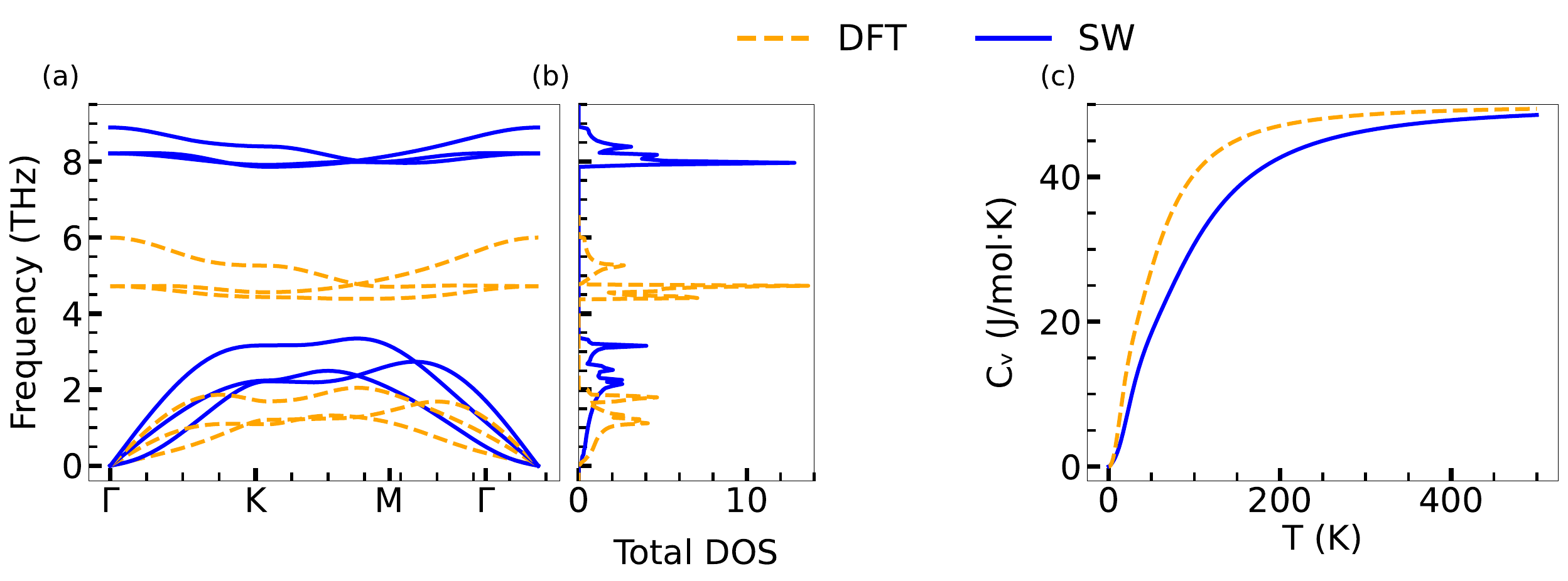}
	\caption{Prediction of (a) phonon dispersion curve, (b) density of states, and (c) the variation of specific heat with temperature by SW and comparison with DFT }
	\label{fig:Figure8}
\end{figure}

\subsection{SW\supercite{jiang2017parameterization}: Equation of state of $\beta$-antimonene and $\alpha$-antimonene}
\begin{figure}[H]
    \centering
    \includegraphics[width=1.0\textwidth]{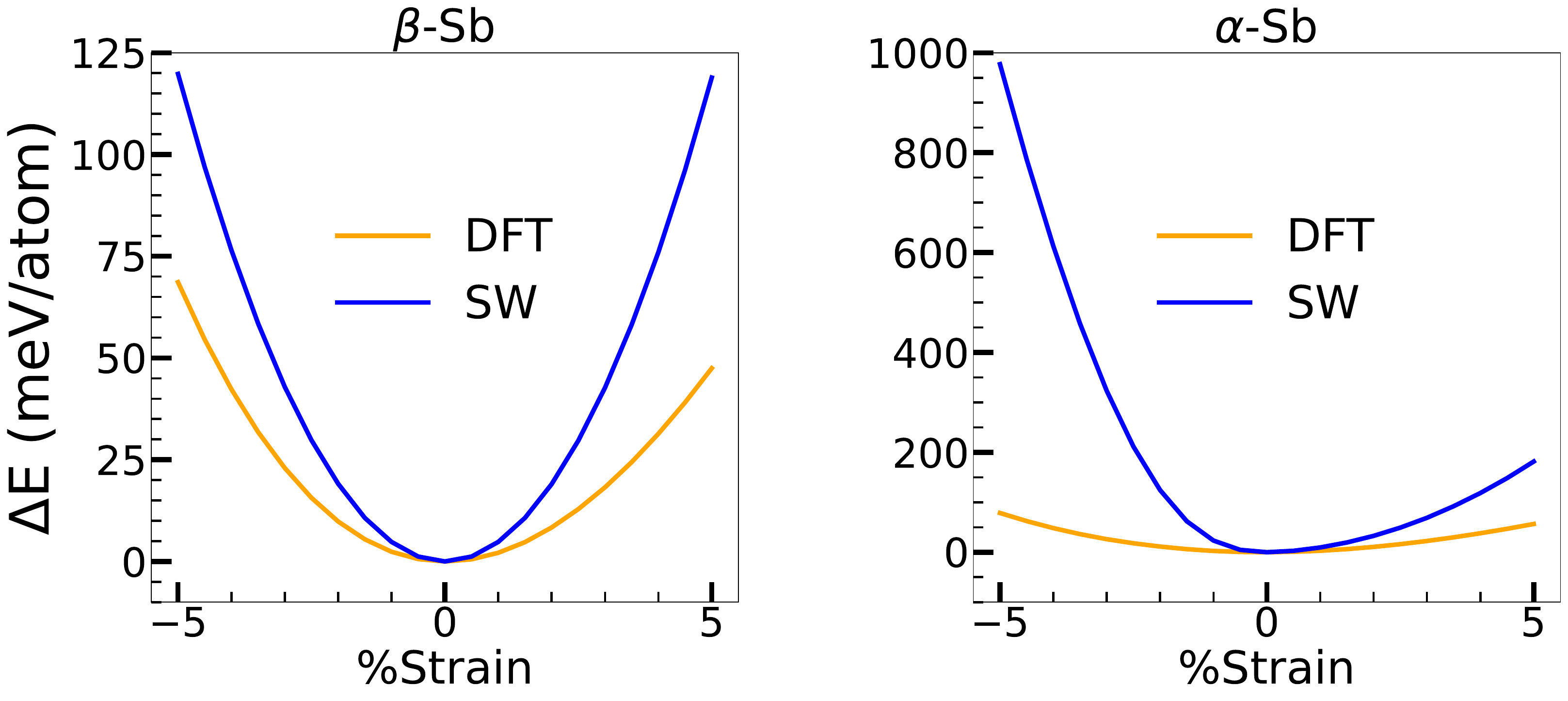}
	\caption{Equation of state of $\beta$-antimonene and $\alpha$-antimonene predicted by SW potential and compared with DFT calculations}
	\label{fig:Figure8}
\end{figure}

\section{Prediction of mechanical fracture}

\begin{figure}[H]
    \centering
    \includegraphics[width=1.0\textwidth]{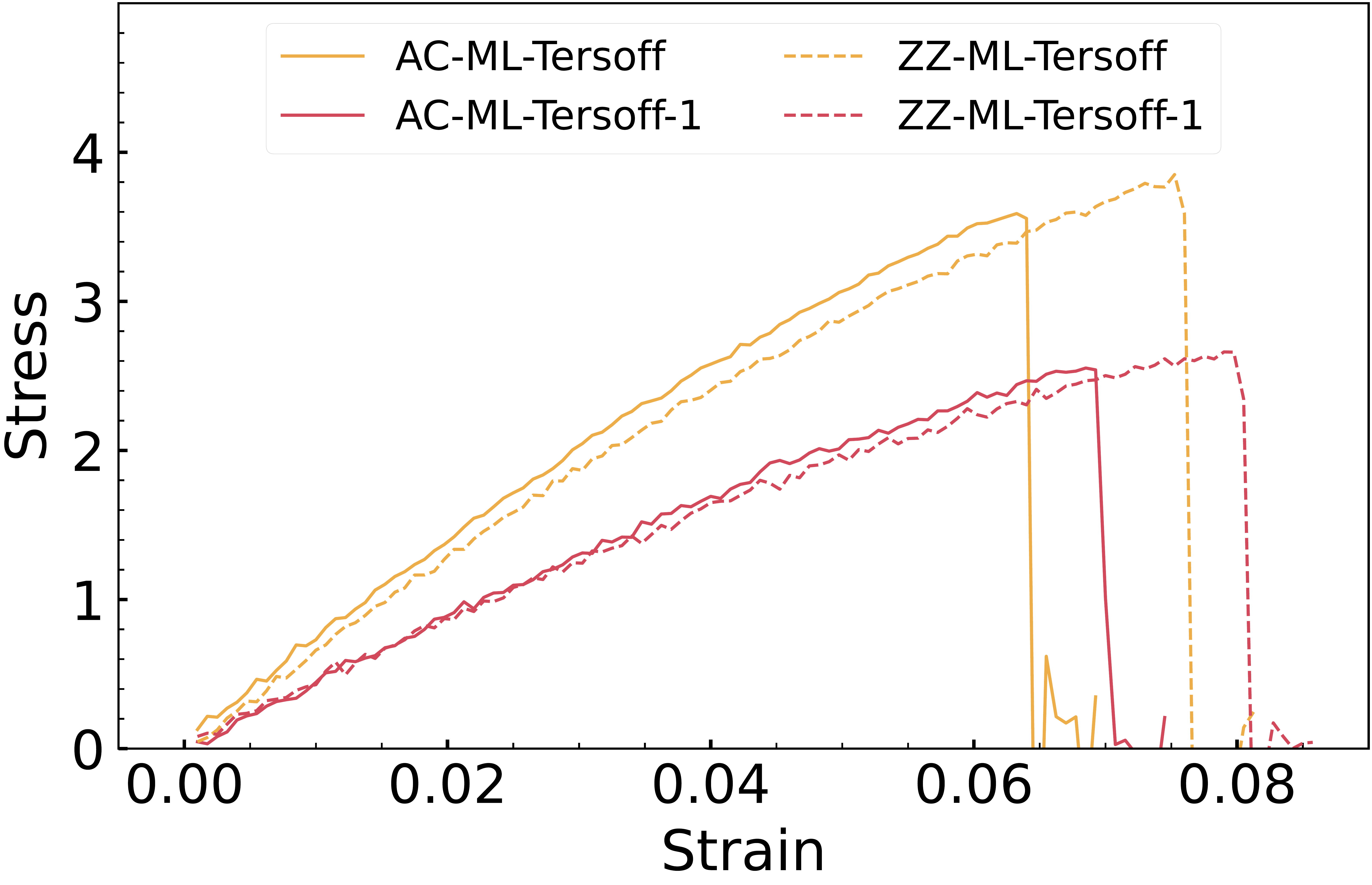}
	\caption{Stress-strain curve of $\beta$-antimonene predicted by ML-Tersoff and ML-Tersoff-1 at 300K}
	\label{fig:Figure8}
\end{figure}

\section{Bond order function \( b_{ij} \) of ML-Tersoff and ML-Tersoff-1}

\begin{figure}[H]
    \centering
    \includegraphics[width=1.0\textwidth]{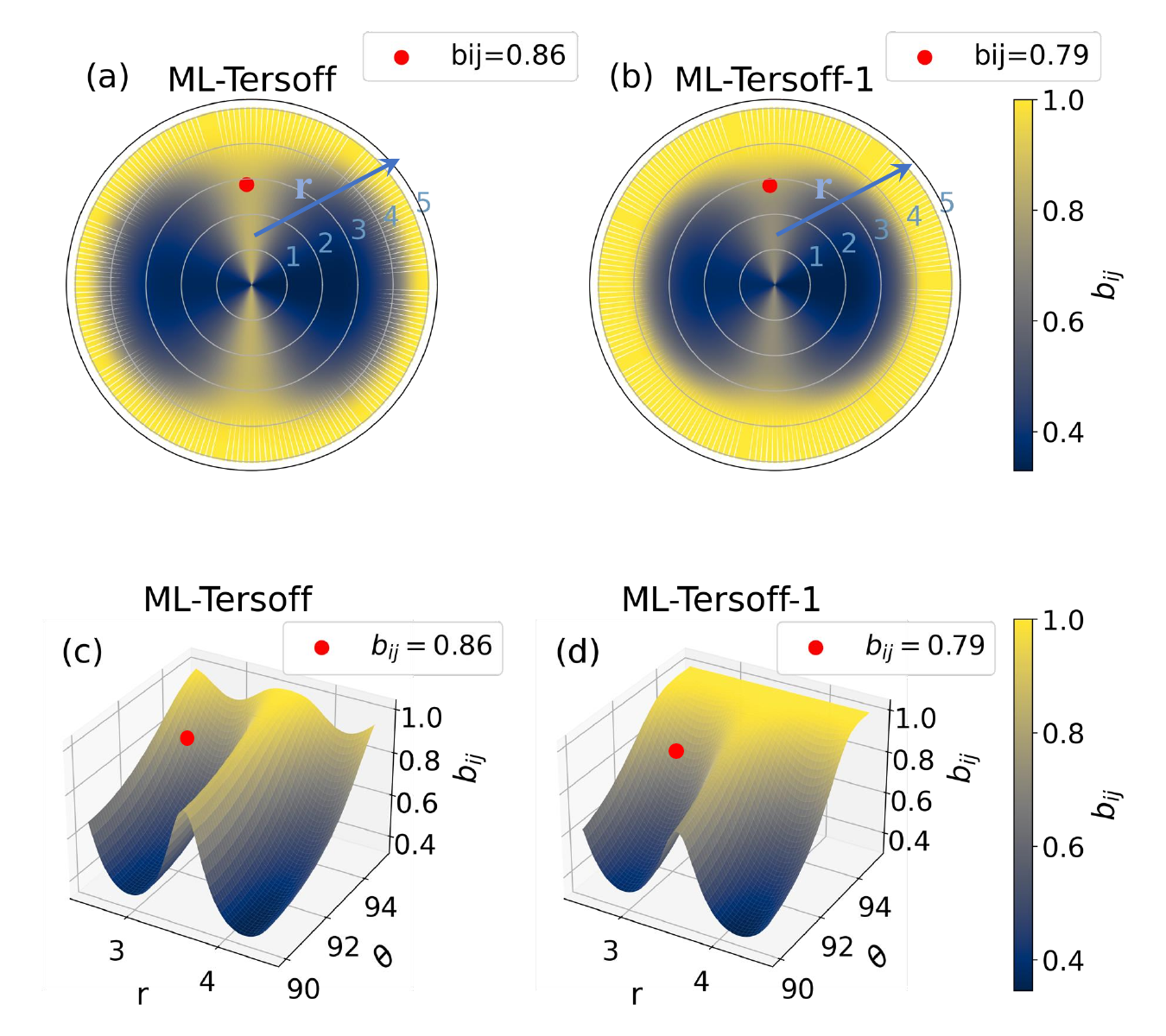}
	\caption{Variation in the bond order function \( b_{ij} \) of the Tersoff potential, as it relates to the radial distance \( r \) (distance between two atoms) and bond angle \(\theta\) (angle formed by atoms \( i \), \( j \), and \( k \), with \( j \) as the central atom connected to atoms \( i \) and \( k \)). It is assumed that the neighboring atoms \( i \) and \( k \) of atom \( j \) are identical. This bond order function is evaluated at the equilibrium radial distance \( r_0 \) and equilibrium bond angle \( \theta_0 \), for models ML-Tersoff and ML-Tersoff-1.}
	\label{fig:bij_finaldiagram1}
\end{figure}

\section{Fracture stress and strain of antimonene at predicted by ML-Tersoff and ML-Tersoff-1, compared with DFT reference values from literature}

\begin{table}[h]
\centering
\caption{Fracture strain ($\varepsilon$) and fracture stress ($\sigma$, N/m) of antimonene at 0K along armchair (AC) and zigzag (ZZ) directions predicted by ML-Tersoff, ML-Tersoff-1, and compared with DFT reference values from literature.}
\label{tab:fracture}
\begin{tabular}{lcccc}
\hline
 & $\varepsilon_{\mathrm{AC}}$ & $\sigma_{\mathrm{AC}}$ (N/m) & $\varepsilon_{\mathrm{ZZ}}$ & $\sigma_{\mathrm{ZZ}}$ (N/m) \\
\hline
ML-Tersoff     & 0.114 & 6.118 & 0.120 & 7.209 \\
ML-Tersoff-1   & 0.130 & 4.158 & 0.122 & 4.890 \\
DFT1\supercite{liu2019strain}           & 0.200 & 3.750 & 0.210 & 3.140 \\
DFT2\supercite{wang2015atomically}          & 0.170 & ---   & 0.150 & ---   \\
\hline
\end{tabular}
\end{table}

\newpage

\printbibliography